\pdfoutput=1
\documentclass[10pt,pra,aps,superscriptaddress,nofootinbib,twocolumn,longbibliography]{revtex4-1}
\usepackage{amsmath,bbm}
\usepackage{amsthm}
\usepackage{amsmath}
\usepackage{latexsym}
\usepackage{amssymb}
\usepackage{float}
\usepackage{graphicx}
\usepackage{cancel}
\usepackage{color}
\usepackage{mathpazo}
\usepackage{comment}
\usepackage[colorlinks=true,linkcolor=blue,citecolor=magenta,urlcolor=blue]{hyperref}
\usepackage{mathpazo}

\newcommand{\be}{\begin{equation}}
\newcommand{\ee}{\end{equation}}
\newcommand{\ben}{\begin{eqnarray}}
\newcommand{\een}{\end{eqnarray}}

\newcommand{\ket}[1]{|#1\rangle}
\newcommand{\bra}[1]{\langle#1|}

\newcommand{\im}{\mathbbm{i}}

\newcommand{\wc}{\omega_{\mathrm C}}
\newcommand{\wq}{\omega_{\mathrm Q}}
\newcommand{\La}{\Lambda}

\newcommand{\EQ}{E^{\mathrm Q}}

\newcommand{\Dq}[1]{D^{\mathrm Q}_{#1}}

\newcommand{\OmC}{\Omega}
\newcommand{\mwc}{\overline{\omega}_{\mathrm C}}
\newcommand{\braket}[2]{\langle #1|#2\rangle}
\newcommand{\Tr}{\operatorname{Tr}}
\newcommand{\id}{\mathbbm{1}}
\newcommand{\va}{\mathbf{a}}
\newcommand{\vone}{\mathbf{1}}

\def\squareforqed{\hbox{\rlap{$\sqcap$}$\sqcup$}}
\def\qed{\ifmmode\squareforqed\else{\unskip\nobreak\hfil
\penalty50\hskip1em\null\nobreak\hfil\squareforqed
\parfillskip=0pt\finalhyphendemerits=0\endgraf}\fi}
\def\endenv{\ifmmode\;\else{\unskip\nobreak\hfil
\penalty50\hskip1em\null\nobreak\hfil\;
\parfillskip=0pt\finalhyphendemerits=0\endgraf}\fi}

\makeatletter
\newtheorem*{rep@theorem}{\rep@title}
\newcommand{\newreptheorem}[2]{%
\newenvironment{rep#1}[1]{%
 \def\rep@title{#2 \ref{##1}}%
 \begin{rep@theorem}}%
 {\end{rep@theorem}}}
\makeatother

\newtheorem{theorem}{Theorem}
\newreptheorem{theorem}{Theorem}

\newtheorem{lemma}{Lemma}

\newtheorem{coro}{Corollary}

\begin{document}

\title{The quantum state is arbitrarily close to being real in sufficiently large-dimensional Hilbert spaces: A $\psi$-ontology theorem without auxiliary assumptions}

\author{Debashis Saha}
\affiliation{Department of Physics, School of Basic Sciences, Indian Institute of Technology Bhubaneswar, Odisha 752051, India}
\author{Sagnik Ray}
\affiliation{School of Physics, Indian Institute of Science Education and Research Thiruvananthapuram, Kerala 695551, India}
\author{Satyaki Manna}
\affiliation{Department of Physics, School of Basic Sciences, Indian Institute of Technology Bhubaneswar, Odisha 752051, India}
\author{Matthew Leifer}
\affiliation{
Institute for Quantum Studies, Chapman University
One University Drive, Orange, CA, 92866, USA}
\affiliation{Schmid College of Science and Technology, Chapman University
One University Drive, Orange, CA, 92866, USA}

\begin{abstract}
In a $\psi$-epistemic ontological model, quantum states represent mere knowledge of an underlying reality, so the indistinguishability of nonorthogonal states can be attributed to the overlap of their probability distributions over ontic states. Existing no-go theorems for $\psi$-epistemic models that rely on no auxiliary assumptions do not conclusively rule out such an explanation, since they bound the epistemic overlap only for pairs of states whose quantum overlap also tends to zero. Here we prove that, in every ontological model that reproduces the predictions of quantum theory, there are families of states in which the epistemic overlap \textit{vanishes} for almost all pairs, while the quantum overlap of every pair tends to \textit{unity} as the dimension grows. Moreover, if the ontological model is extended to transformations, the epistemic overlap must vanish for every pair of distinct pure states. To prove these results, we derive three noise-robust inequalities that bound the total epistemic overlap of a set of pure states from above in terms of operational quantities, namely state discrimination and exclusion probabilities. Using low-overlap spherical codes and random frames, we show that, for any fixed nonzero quantum overlap, the required dimension grows only logarithmically with the number of states, so that the mean epistemic overlap decays exponentially with the dimension. Conversely, we construct ontological models showing that neither a finite set of states nor a fixed dimension can force the epistemic overlap of arbitrarily close states to vanish.
\end{abstract}

\maketitle

\section*{Introduction}
Quantum theory was the first physical theory to describe systems by an abstract state, rather than by variables such as position and momentum that match our intuition about the world. This has led to a lasting debate about the nature of the quantum state: does it describe the physical reality of a system, or merely an agent's knowledge about it? The question, first raised by Einstein, de Broglie and Bohm~\cite{epr,bohm1,bohm2,FreireJr2015-FRETQD}, remains central to the foundations of quantum theory, and it was later made precise within the framework of ontological models~\cite{HarriganSpekkens,Leifer-review}. In this framework, a system is assumed to possess observer-independent attributes, its ontic state, and the question becomes whether the quantum state is uniquely determined by the ontic state, so that it can be regarded as an element of reality. If the probability distributions over ontic states associated with distinct quantum states overlap, so that an ontic state cannot be assigned to a unique quantum state, the model is called $\psi$-epistemic. The indistinguishability of two non-orthogonal states $\psi$ and $\phi$, quantified by their quantum overlap $\wq(\psi,\phi)=1-\sqrt{1-|\braket\psi\phi|^2}$, could then be explained by the overlap $\wc(\psi,\phi)$ of their distributions, the epistemic overlap. Every model satisfies $\wc\le\wq$~\cite{Barrett}, and a model with $\wc=\wq$ for all pairs of states is called maximally $\psi$-epistemic. The theorems of Pusey, Barrett and Rudolph~\cite{PBR} and of Colbeck and Renner~\cite{Colbeck-Renner} exclude $\psi$-epistemic models under additional assumptions; without such assumptions, $\psi$-epistemic models exist in every dimension~\cite{Lewis,Aaronson}. While the Kochen--Specker model is maximally $\psi$-epistemic for a qubit with projective measurements~\cite{KS}, no model reproducing quantum theory can be maximally $\psi$-epistemic in dimension $d\ge3$~\cite{Leifer-Maroney,Barrett}, that is, $\wc<\wq$ for some pairs of states. Moreover, the ratio $\wc/\wq$ must become arbitrarily small for suitably chosen pairs~\cite{Barrett,Leifer,Branciard}. In all these constructions, however, $\wq$ itself tends to zero as the ratio vanishes, so the states involved become nearly orthogonal.

The refutation of $\psi$-epistemic models therefore remains essentially open. To conclusively rule out an epistemic explanation of the indistinguishability of non-orthogonal states, one must show, without any auxiliary assumptions, that $\wc$ vanishes in every ontological model while $\wq$ remains bounded away from zero~\cite{ETHZurich,ytube,rad}. This has remained elusive so far. The strongest form of such a no-go result, the Holy Grail for $\psi$-ontologists, would show that $\wc$ vanishes in every model even for arbitrarily close quantum states, i.e., $\wq-\wc$ tends to unity.

In this work, we establish precisely this. We show that, in every ontological model reproducing quantum theory, a quantum state can have vanishing epistemic overlap with almost all members of a family of states, while its quantum overlap with each of them tends to unity as the dimension $d$ grows. Explicitly, for a family of $n$ states in dimension $d=n+1$, each state has $\wc\le n^{-1/4}$ with all but a fraction $n^{3/4}/(n-1)$ of its partners, whereas every pair has $\wq\ge1-\sqrt2\,n^{-1/4}$. Our tools are three noise-robust inequalities that bound the total epistemic overlap of $n$ states by operational quantities, namely state discrimination and exclusion probabilities, and that become vanishingly small for suitable ensembles of states. Moreover, if the ontological model is extended to transformations, with each pure state represented by a single distribution, the epistemic overlap must vanish for every pair of distinct pure states. Using low-overlap spherical codes and random frames, we further show that, for any fixed nonzero $\wq$, the required dimension grows only logarithmically with the number of states, so that the mean epistemic overlap $\mwc$ decays exponentially with $d$. Particularly, we obtain $1-\wq=O(d^{-1/4})$ together with $\mwc\le e^{-\Omega(\sqrt d)}$. Finally, we show that such a statement is necessarily asymptotic in both $n$ and $d$. For every finite set of $n$ states, there is a model in which every non-orthogonal pair has $\wc\ge\wq/(n-1)>0$, which also shows that the $1/n$ decay of our bounds is optimal. And in every fixed dimension $d$, a single model gives $\wc\ge\frac7{16}\bigl(1-\frac2\pi\bigr)$ to every pair with $1-\wq\le1/(4\pi d^{3/2})$. 

From here on, we discuss the framework of ontological models and then present the three inequalities. The first bounds the total epistemic overlap of all pairs, the second bounds the epistemic overlaps of a single state with all others, and the third refines the first using two-outcome discrimination. We then show how, for suitable ensembles of states, the mean epistemic overlap becomes vanishingly small while the quantum overlaps become arbitrarily close to unity, first in a dimension growing with the number of states and then in a dimension growing only logarithmically with it.

\section*{Framework}
An ontological model assigns to each pure state $\ket{\psi_i}$ a probability
density $\mu_i^\lambda\equiv\mu_{\psi_i}(\lambda)\ge0$ on a space $\La$ of
ontic states, $\int_\La\mu_i^\lambda\,d\lambda=1$, and to each outcome $m$ of
a measurement $\{M_m\}$ a response function $\xi_m^{\lambda,M} \equiv \xi(m|\lambda,M)\ge0$ with
$\sum_m\xi(m|\lambda,M)=1$. The model reproduces quantum theory if
$\int_\La\xi_m^{\lambda,M} \mu_i^\lambda\,d\lambda=\bra{\psi_i}M_m\ket{\psi_i}$.
The epistemic and quantum overlaps of two states are
\begin{align}
  \wc(\psi_i,\psi_j)&=\int_\La\min\{\mu_i^\lambda,\mu_j^\lambda\}\,d\lambda,\\
  \wq(\psi_i,\psi_j)&=1-\sqrt{1-|\braket{\psi_i}{\psi_j}|^2},
\end{align}
and $\wc\le\wq$ in every model~\cite{Barrett}. For $n$ states, we write
\be 
\mwc=\binom n2^{-1}\sum_{i<j}\wc(\psi_i,\psi_j)
\ee 
for the mean epistemic
overlap.

Let $\Dq n$ be the optimal probability of identifying the label of a uniformly chosen state from $\{\psi_i\}_{i=1}^n$, $\Dq n = \max_{\{M_i\}}\frac1n \sum_{i=1}^n \bra{\psi_i}M_i\ket{\psi_i}$. For a subset $S\subseteq[n]=\{1,\dots,n\}$ we consider the optimal average exclusion error
$\EQ(S)=\min_{\{M_i\}}\frac1{|S|}\sum_{i\in S}\bra{\psi_i}M_i\ket{\psi_i}$, where the minimum is over $|S|$-outcome POVMs $\{M_i\}_{i\in S}$. The set $S$ is antidistinguishable whenever $\EQ(S)=0$.  

\begin{lemma}\label{lem:excl}
Let $S\subseteq[n]$, $|S|=m$; then, 
\be
 \int_\La\max_i \mu_i^\lambda\,d\lambda \ge n\Dq n, \qquad   \OmC(S)\le m\,\EQ(S),
\ee
where we define the common epistemic overlap
\be
  \OmC(S)=\int_\La\min_{i\in S}\mu_i^\lambda\,d\lambda .
\ee
\end{lemma}
\begin{proof}
For any set of state $\{\ket{\psi_i}\}_i$ and any POVM $\{M_i\}$ with response functions $\xi^{\lambda,M}_i$, $\sum_{i}\bra{\psi_i}M_i\ket{\psi_i}
  = \int_\La\sum_{i}\xi^{\lambda,M}_i\mu_i^\lambda d\lambda$, and 
\be \label{eq:p-ub-lb}
\int_\La\min_{i}\mu_i^\lambda\,d\lambda \le \int_\La\sum_{i}\xi^{\lambda,M}_i\mu_i^\lambda d\lambda  
\le\int_\La\max_{i}\mu_i^\lambda\,d\lambda , 
\ee
since $\sum_{i}\xi_i=1$. Taking the upper bound in \eqref{eq:p-ub-lb} with $i\in [n]$ yields the first relation. While taking the lower bound in \eqref{eq:p-ub-lb} with $i\in S$ gives the second relation.
\end{proof}

\section*{Upper bounds on epistemic overlap}
All three inequalities providing upper bounds on epistemic overlaps rest on a pointwise analysis of the vector of ontic densities $(\mu_1^\lambda,\dots,\mu_n^\lambda)$ at a fixed ontic state $\lambda$, which decomposes into flat layers (Lemma~\ref{lem:layers} in the Appendix). The first inequality bounds the total epistemic overlap of all pairs.

\begin{theorem}[First inequality]\label{thm:first}
Let $k\ge2$ and $n\ge k+1$. In every ontological model reproducing quantum
theory,
\begin{align}
  \sum_{i<j}\wc(\psi_i,\psi_j)
  \le\frac k2\,n\bigl(1-\Dq n\bigr)
   +\frac{k(k+1)}2\!\!\sum_{|S|=k+1}\!\!\EQ(S).\label{eq:T1b}
\end{align}
\end{theorem}
When every $(k+1)$-subset is
antidistinguishable, the second term on the right-hand side of \eqref{eq:T1b} vanishes.

\begin{coro}\label{cor:first}
If every $(k+1)$-subset of $\{\psi_i\}_{i=1}^n$ is antidistinguishable, then
\be\label{eq:C1}
  \sum_{i<j}\wc(\psi_i,\psi_j)\le\frac k2\,n\bigl(1-\Dq n\bigr),\quad
  \mwc\le\frac{k\,(1-\Dq n)}{n-1}.
\ee
\end{coro}

The second inequality bounds the epistemic overlaps of a single state with all others. In contrast to Theorem~\ref{thm:first}, it requires information only about the subsets containing that state.

\begin{theorem}[Second inequality]\label{thm:perstate}
Let $k\ge2$, $n\ge k+1$, and fix $i\in[n]$. In every ontological model reproducing quantum theory,
\be\label{eq:perstate}
  \sum_{j\ne i}\wc(\psi_i,\psi_j)\le(k-1)+(k+1)\!\!\sum_{\substack{S\ni i\\|S|=k+1}}\!\!\EQ(S).
\ee
\end{theorem}
\begin{coro}\label{cor:perstate}
If every $(k+1)$-subset containing $\psi_i$ is antidistinguishable, then $\sum_{j\ne i}\wc(\psi_i,\psi_j)\le k-1$. Moreover, if every $(k+1)$-subset is antidistinguishable, then by averaging over $i$, we have $\mwc\le\frac{k-1}{n-1}$.
\end{coro}
Neither of Theorems~\ref{thm:first} and~\ref{thm:perstate} implies the other. Comparing Corollaries \ref{cor:first} and \ref{cor:second}, we see that Theorem~\ref{thm:first} is better when $\Dq n>\frac1k$, and vice versa.

On a different note, substituting $k=2$ in Theorem~\ref{thm:perstate} leads to the 
the inequality obtained in \cite{Branciard}. 

The third inequality refines Theorem~\ref{thm:first} by replacing state discrimination with two-outcome, one-versus-rest discrimination. For a real number $x$ we write $x_+=\max\{x,0\}$, and for a Hermitian operator
$A=\sum_i\lambda_i\ket{v_i}\bra{v_i}$ we write
$A_+=\sum_{\lambda_i>0}\lambda_i\ket{v_i}\bra{v_i}$, so that
$\Tr A_+=\Tr(\Pi_+A)$, where $\Pi_+$ is the projector onto the positive eigenspace of $A$.

\begin{theorem}[Third inequality]\label{thm:second}
Let $k\ge2$, $n\ge k+1$, $\beta=\frac1{k-1}$, and
\be
  W_i=\ket{\psi_i}\bra{\psi_i}-\beta\sum_{j\ne i}\ket{\psi_j}\bra{\psi_j}.
\ee
Every ontological model reproducing quantum theory satisfies
\begin{align}
  \sum_{i<j}\wc
  &\le\frac{k-1}2\sum_{i=1}^n\bigl[1-\Tr(W_i)_+\bigr]\notag\\
  &\quad+\frac{(k+1)^2}2\!\!\sum_{|S|=k+1}\!\!\EQ(S).\label{eq:T3}
\end{align}
\end{theorem}

\begin{coro}\label{cor:second}
If every $(k+1)$-subset is antidistinguishable, then
$\sum_{i<j}\wc\le\frac{k-1}2\sum_i[1-\Tr(W_i)_+]$.
\end{coro}

\begin{coro}\label{cor:3better1}
If every $(k+1)$-subset is antidistinguishable, the bound of Corollary~\ref{cor:second} is never weaker than that of Corollary~\ref{cor:first}:
\be\label{eq:3better1}
\frac{k-1}2\sum_{i=1}^n\bigl[1-\Tr(W_i)_+\bigr]\;\le\;\frac k2\,n\bigl(1-\Dq n\bigr).
\ee
\end{coro}
\begin{proof}
For a Hermitian $A=\sum_l\lambda_l\ket{v_l}\bra{v_l}$ and any operator $0\preceq E\preceq\id$, we have $0\le\bra{v_l}E\ket{v_l}\le1$, hence $\Tr(AE)=\sum_l\lambda_l\bra{v_l}E\ket{v_l}\le\sum_{\lambda_l>0}\lambda_l=\Tr A_+$. Let $\{M_i\}_{i=1}^n$ be a POVM attaining $\Dq n$, and apply this with $A=W_i$ and $E=M_i$:
\begin{align}
\sum_{i}\Tr(W_i)_+&\ge\sum_{i}\Tr(W_iM_i)\nonumber\\
&=\sum_i\bra{\psi_i}M_i\ket{\psi_i}-\beta\sum_i\sum_{j\ne i}\bra{\psi_j}M_i\ket{\psi_j}.
\end{align}
The first sum equals $n\Dq n$. In the double sum, exchange the order of summation: for fixed $j$, $\sum_{i\ne j}M_i=\id-M_j$, so the double sum equals $\sum_j\bigl(1-\bra{\psi_j}M_j\ket{\psi_j}\bigr)=n(1-\Dq n)$. With $\beta=\frac1{k-1}$,
\be
\sum_i\Tr(W_i)_+\ge n\Dq n-\frac{n(1-\Dq n)}{k-1}=\frac{n(k\Dq n-1)}{k-1}.
\ee
Therefore $\frac{k-1}2\sum_i[1-\Tr(W_i)_+]\le\frac{k-1}2\,n-\frac n2(k\Dq n-1)=\frac k2\,n(1-\Dq n)$.
\end{proof}

The proofs of Theorems~\ref{thm:first}--\ref{thm:second} are given in the Appendix. All three inequalities are noise robust since imperfect antidistinguishability enters only through the exclusion error terms $\EQ(S)$.

\section*{Vanishing epistemic overlap for arbitrarily close quantum states}
We now apply the inequalities to ensembles in which every $(k+1)$-subset is antidistinguishable while all pairwise inner products are large.

\begin{theorem}\label{thm:construction}
Let $k\ge2$, $n\ge k+1$, $\gamma_k=\frac{k-1}k$, and let
$\{\ket0,\ket1,\dots,\ket n\}$ be an orthonormal basis of
$\mathbb C^{n+1}$. Define
\be\label{eq:states}
  \ket{\psi_i}=\sqrt{\gamma_k}\,\ket0+\sqrt{1-\gamma_k}\,\ket i,
  \qquad i=1,\dots,n .
\ee
Then every pair satisfies $\braket{\psi_i}{\psi_j}=\gamma_k$ and
$\wq(\psi_i,\psi_j)=1-\sqrt{2k-1}/k$, and in every ontological model $\mwc\le\frac{k-1}n$. Consequently, (a) for fixed $k$ and $n\to\infty$,
$\mwc\to0$ while $\wq$ remains fixed; (b) for $k_n=\lceil\sqrt n\,\rceil$
($n\ge3$), $\mwc<1/\sqrt n\to0$ while $\wq\ge1- \sqrt{2}n^{-\frac14} \to1$.
\end{theorem}
\begin{proof}
Due to Example 3.3 of Ref. \cite{JRS}, for $|S|=k+1$ equiangular states given by \eqref{eq:states} are antidistinguishable if and only if $\gamma_k = \frac{k-1}{k}$, which is precisely the case here.
Next, the operators
$M_i=\ket i\bra i+\frac1n\ket0\bra0$ form a POVM on $\mathbb C^{n+1}$ with
$\bra{\psi_i}M_i\ket{\psi_i}=(1-\gamma_k)+\gamma_k/n$, hence
$1-\Dq n\le\gamma_k\frac{n-1}n$.
Consequently, Corollary~\ref{cor:first} gives
$\sum_{i<j}\wc\le\frac{(k-1)(n-1)}2$, i.e., $\mwc\le\frac{k-1}n$. This proves statement (a). For statement (b), the upper bound on $\mwc$ follows from the fact that when $k_n-1 =\lceil\sqrt n\,\rceil -1 <\sqrt n$, and the lower bound on $\wq$ follows from
$\sqrt{2k-1}/k\le\sqrt{2/k} \le \sqrt{2}n^{-\frac14}$.
\end{proof}

\begin{theorem}[Almost all partners]\label{thm:almostall}
Let $k\ge2$, $n\ge k+1$, fix $i\in[n]$, and suppose that every $(k+1)$-subset
of $\{\psi_j\}_{j=1}^n$ containing $\psi_i$ is antidistinguishable. Then in
every ontological model reproducing quantum theory, for every $\tau>0$, at
least $n-1-\frac{k-1}{\tau}$ of the $n-1$ partners $\psi_j$ of $\psi_i$ satisfy $\wc(\psi_i,\psi_j)\le\tau$.
In particular, for the states~\eqref{eq:states} with
$k_n=\lceil\sqrt n\,\rceil$ and $\tau=n^{-1/4}$, every state $\psi_i$ has
$\wc(\psi_i,\psi_j)\le n^{-1/4}$ with at least $n-1-n^{3/4}$ of its $n-1$
partners, i.e., with a fraction at least $1-n^{3/4}/(n-1)$ of them, while every
pair has $\wq\ge1-\sqrt2\,n^{-1/4}$.
\end{theorem}
\begin{proof}
By Corollary~\ref{cor:perstate}, $\sum_{j\ne i}\wc(\psi_i,\psi_j)\le k-1$.
Since all overlaps are nonnegative, the number $N_\tau$ of partners with
$\wc(\psi_i,\psi_j)>\tau$ satisfies
$\tau N_\tau\le\sum_{j\ne i}\wc(\psi_i,\psi_j)\le k-1$, i.e.,
$N_\tau\le(k-1)/\tau$, which is Markov's inequality~\cite{Markov}. Hence at
least $n-1-(k-1)/\tau$ partners satisfy $\wc\le\tau$. For the
states~\eqref{eq:states} with $k_n=\lceil\sqrt n\,\rceil$, every
$(k_n+1)$-subset is antidistinguishable by Theorem~\ref{thm:construction}, and
$k_n-1<\sqrt n$. With $\tau=n^{-1/4}$ this gives $(k_n-1)/\tau<n^{3/4}$, and
dividing by $n-1$ yields the stated fraction. The bound on $\wq$ was shown in
Theorem~\ref{thm:construction}.
\end{proof}

The above Theorem~\ref{thm:almostall} shows that the epistemic overlap vanishes not
merely on average, nor for a single pair, but for asymptotically almost all
partners of every state, since $n\to\infty$, each state has
$\wc\le n^{-1/4}\to0$ with a fraction of its partners tending to one, while
the quantum overlap of every pair tends to unity. The same conclusion holds for
the constructions of the Appendix, whose $(k+1)$-subsets are also
antidistinguishable. 
Now, we strengthened this result to every pair.

\begin{theorem}[$\psi$-ontology]\label{thm:allpairs}
Consider the extension of the ontological model to transformations that represent CPT maps into systems of arbitrarily large dimension. Then $\wc(\psi,\phi)=0$ for every pair of distinct pure states, i.e., the model is $\psi$-ontic.
\end{theorem}
\begin{proof}
Consider an ontological model in which every pure state $\psi$ is represented by a single distribution $\mu_\psi$, irrespective of the procedure by which it is prepared, and in which, as usual~\cite{HarriganSpekkens,Leifer-review}, every CPT map $\mathcal E$ is represented by a transition kernel $\gamma_{\mathcal E}(\lambda'|\lambda)$. In particular, if $\mathcal E(\psi)=\psi'$, then
\be\label{eq:kernel}
\mu_{\psi'}(\lambda')=\int_\La\gamma_{\mathcal E}(\lambda'|\lambda)\,\mu_\psi(\lambda)\,d\lambda .
\ee
Here $\lambda'$ belongs to the ontic space $\La'$ of the output system, $\gamma_{\mathcal E}(\lambda'|\lambda)\ge0$, and $\int_{\La'}\gamma_{\mathcal E}(\lambda'|\lambda)\,d\lambda'=1$ for every $\lambda$.

We first show that the epistemic overlap cannot decrease when the quantum overlap increases. Let $\psi,\phi$ and $\psi',\phi'$ be pure states, possibly of systems of different dimensions, with $|\braket\psi\phi|\le|\braket{\psi'}{\phi'}|$. Then there is a CPT map $\mathcal E$ with $\mathcal E(\psi)=\psi'$ and $\mathcal E(\phi)=\phi'$. This is the two-state case of Uhlmann's condition for transformations between sets of pure states~\cite{Uhlmann,CJW}. The condition requires $\braket\psi\phi=\braket{\psi'}{\phi'}\,c$ for some complex number $c$ with $|c|\le1$, which holds precisely when $|\braket\psi\phi|\le|\braket{\psi'}{\phi'}|$ (with $c=0$ if both inner products vanish). Let $\gamma_{\mathcal E}$ be the transition kernel of this map. By Eq.~\eqref{eq:kernel}, for every $\lambda'\in\La'$,
\begin{align}
\mu_{\psi'}(\lambda')&=\int_\La\gamma_{\mathcal E}(\lambda'|\lambda)\,\mu_\psi(\lambda)\,d\lambda\nonumber\\
&\ge\int_\La\gamma_{\mathcal E}(\lambda'|\lambda)\min\{\mu_\psi(\lambda),\mu_\phi(\lambda)\}\,d\lambda ,
\end{align}
since $\gamma_{\mathcal E}\ge0$ and $\mu_\psi\ge\min\{\mu_\psi,\mu_\phi\}$. The same lower bound holds for $\mu_{\phi'}(\lambda')$, and hence for $\min\{\mu_{\psi'}(\lambda'),\mu_{\phi'}(\lambda')\}$. Integrating over $\lambda'$, exchanging the order of integration, and using the normalization of $\gamma_{\mathcal E}$, we obtain
\begin{align}
\wc(\psi',\phi')&=\int_{\La'}\min\{\mu_{\psi'},\mu_{\phi'}\}\,d\lambda'\nonumber\\
&\ge\int_\La\Bigl[\int_{\La'}\gamma_{\mathcal E}(\lambda'|\lambda)\,d\lambda'\Bigr]\min\{\mu_\psi(\lambda),\mu_\phi(\lambda)\}\,d\lambda\nonumber\\
&=\wc(\psi,\phi).\label{eq:monotone}
\end{align}

Next, let $D\ge k+2$ and consider the $n=D-1\ge k+1$ states~\eqref{eq:states}, which lie in $\mathbb C^{n+1}=\mathbb C^D$. By Theorem~\ref{thm:construction}, their mean epistemic overlap satisfies $\mwc\le\frac{k-1}{n}=\frac{k-1}{D-1}$. Since a mean cannot be smaller than all of its terms, at least one pair $(\psi_i,\psi_j)$ satisfies
\be\label{eq:goodpair}
\wc(\psi_i,\psi_j)\le\frac{k-1}{D-1}.
\ee
Which pair this is may depend on the model, but every pair has $|\braket{\psi_i}{\psi_j}|=\gamma_k$.

Finally, let $\psi,\phi\in\mathbb C^d$ be distinct pure states, so that $|\braket\psi\phi|<1$. Since $\gamma_k=(k-1)/k\to1$ as $k\to\infty$, we can fix $k\ge2$ with $\gamma_k\ge|\braket\psi\phi|$. For every $D\ge k+2$, take the pair $(\psi_i,\psi_j)$ in $\mathbb C^D$ satisfying Eq.~\eqref{eq:goodpair}. Since $|\braket\psi\phi|\le\gamma_k=|\braket{\psi_i}{\psi_j}|$, there is a CPT map from the $d$-dimensional system to the $D$-dimensional one that takes $\psi$ to $\psi_i$ and $\phi$ to $\psi_j$. Eq.~\eqref{eq:monotone} then gives
\be
\wc(\psi,\phi)\le\wc(\psi_i,\psi_j)\le\frac{k-1}{D-1}\quad\text{for every }D\ge k+2 .
\ee
Letting $D\to\infty$ yields $\wc(\psi,\phi)=0$. Since this holds for every pair of distinct pure states, their distributions have disjoint supports up to sets of measure zero, i.e., the model is $\psi$-ontic~\cite{HarriganSpekkens}.
\end{proof}


While Theorem~\ref {thm:construction} follows from the first inequality \eqref{eq:C1}, the third inequality provides a better upper bound on the mean epistemic overlap.
\begin{theorem}\label{thm:equi}
Let $k\ge2$, $n\ge k+1$, $\gamma_k=\frac{k-1}k$, and let
$\{\ket{\psi_i}\}_{i=1}^n$ be the states~\eqref{eq:states}. Then every
ontological model reproducing quantum theory satisfies
\be\label{eq:equibound}
  \mwc\le\frac{(k-1)^2}{k\,(n-1)},
\ee
while every pair has $\wq(\psi_i,\psi_j)=1-\sqrt{2k-1}/k$. In particular,
for $k=\lceil\sqrt n\,\rceil$ ($n\ge3$) we have $\mwc \le \frac{\sqrt n+1}{n-1} \to0$ and $\wq \ge 1 - \sqrt{2}n^{-\frac14} \to1$
as $n\to\infty$.
\end{theorem}
The bound~\eqref{eq:equibound} improves that of
Theorem~\ref{thm:construction}, since the ratio of the two bounds,
$\frac{(k-1)\,n}{k\,(n-1)}$,
is smaller than $1$ whenever $n>k$; the improvement is by a constant factor
approaching $(k-1)/k$, while both bounds decay as $O(1/n)$. The proof of Theorem~\ref{thm:equi} is provided in the Appendix.

\section*{Finite sets and fixed dimension}
All the above-mentioned bounds on epistemic overlaps decay as $1/n$, and they require the dimension to grow. We now show that both features are unavoidable.

\begin{theorem}\label{thm:finiteset}
Let $\{\psi_1,\dots,\psi_n\}\subset\mathbb C^d$ be any finite set of pure states. There is an ontological model that reproduces the Born rule for all pure states and all POVMs, in which
\be\label{eq:finiteset}
\wc(\psi_i,\psi_j)\;\ge\;\frac{\wq(\psi_i,\psi_j)}{n-1}\quad\text{for every pair } i\ne j.
\ee
In particular, $\wc>0$ for every non-orthogonal pair in the set.
\end{theorem}

Theorem~\ref{thm:finiteset} essentially proves that no finite set can force $\wc=0$ for a non-orthogonal pair. This generalizes the result of Ref.~\cite{Aaronson}, which was shown for projective measurements. Vanishing epistemic overlap is therefore necessarily an asymptotic statement, as $n\to\infty$. Moreover, the $1/n$ decay of all our bounds is optimal in $n$.

The next result concerns a fixed dimension.

\begin{theorem}\label{thm:fixeddim}
For every $d\ge2$ there is an ontological model in $\mathbb C^d$ that reproduces the Born rule for all pure states and all finite-outcome POVMs, in which every pair of pure states with $1-\wq(\psi,\phi)\le\frac1{4\pi d^{3/2}}$ satisfies $\wc(\psi,\phi)\ge\frac7{16}\bigl(1-\frac2\pi\bigr)\approx0.16$.
\end{theorem}

Hence, in any fixed dimension, the epistemic overlap cannot be forced to vanish while $\wq\to1$. A separation in fixed dimension can only involve states with $\wq\le1-1/(4\pi d^{3/2})$. The proofs of Theorems~\ref{thm:finiteset} and~\ref{thm:fixeddim} are given in the Appendix.


For finite sets in a fixed dimension, one can ask how many states are needed to show $\wc<\wq$ for some pair, i.e., to rule out maximally $\psi$-epistemic models. Two states never suffice since for $n=2$, Theorem~\ref{thm:finiteset} gives a model with $\wc\ge\wq$, and $\wc\le\wq$ in every model, $\wc=\wq$. We now show that three states of a qutrit already suffice.
\begin{theorem}[$\wq > \wc$ for three qutrit states] \label{prop:qutrit}For the three qutrit states
\be\label{eq:qutrit}\begin{aligned}\ket{\psi_0}&=\sqrt{\tfrac23}\,\ket0+\sqrt{\tfrac13}\,\ket{1},\\\ket{\psi_{1,2}}&= \sqrt{\tfrac23}\,\ket{0}-\tfrac1{2\sqrt3}\ket{1} \pm\tfrac12 \ket{2},\end{aligned}
\ee 
every ontological model has at least one pair with $\wc\le\frac19<\wq \approx 0.134$.\end{theorem}
\begin{proof} One can verify that $\braket{\psi_i}{\psi_j}=\frac12$, which implies that the triple is perfectly antidistinguishable \cite{Havelock}. The exact value of $\Dq3$ for this triple is $\frac89$, achieved by the orthonormal basis $\ket{m_j}=\sqrt{1/3}\ket0+\sqrt{2/3}\ket{u_j}$, where $\ket{u_j} =\cos\theta_j\ket1+\sin\theta_j\ket2$ with $\theta_j=2\pi j/3$ and $j=0,1,2$. Thus, Corollary~\ref{cor:first} with $n=3$, $k=2$ gives $\frac{1}{3}\sum_{i<j}\wc\le 1-\Dq3=\frac19$. On the other hand, $\wq=1-\frac{\sqrt3}2\approx0.134$ for every pair. \end{proof}
It is noteworthy that the first inequality is essential to the above result, as Corollary~\ref{cor:perstate} alone gives only $\sum_{j\ne i}\wc\le1$ for each state.

\begin{table*}[!]
\begin{ruledtabular}
\begin{tabular}{lcccc}
Construction & Explicit & $d$ vs.\ $n$ & $1-\wq\le$ & $\mwc\le$\\
\hline
Eq.~\eqref{eq:states}, $k\approx\sqrt n$ & yes & $d=n+1$ & $O(d^{-1/4})$ & $O(d^{-1/2})$\\
MUB codes & yes & $n=(d-1)^2$ & $O(d^{-1/4})$ & $O(d^{-3/2})$\\
Greedy, $k\approx d^{1/3}$ & no & $\ln n=\Theta(d^{1/3})$ & $O(d^{-1/6})$ & $e^{-\Omega(d^{1/3})}$\\
RIP, $n=k^2$ & no & $d=O(k\ln k)$ & $O(\sqrt{\ln d/d})$ & $O(\ln d/d)$\\
RIP, $k\approx\sqrt d$ & no & $\ln n=\Theta(\sqrt d)$ & $O(d^{-1/4})$ & $e^{-\Omega(\sqrt d)}$\\
\end{tabular}
\end{ruledtabular}
\caption{Scaling of the quantum and mean epistemic overlaps for the construction of Theorem~\ref{thm:construction} and the constructions of the Appendix. The first two constructions are explicit; the others are existential. All bounds hold in every ontological model reproducing quantum theory and concern all $\binom n2$ pairs.}
\label{tab:compare}
\end{table*}

\section*{Low-dimensional constructions of quantum states}
The construction of Theorem~\ref{thm:construction} uses $n$ states in dimension $d=n+1$, so that letting $\wq$ tend to unity requires the dimension to grow linearly with the number of states. The same separation can be achieved with far fewer dimensions, $n\gg d$, by replacing the orthonormal vectors $\ket i$ in Eq.~\eqref{eq:states} with almost orthogonal vectors $\ket{\varphi_i}$, i.e., low-overlap spherical codes~\cite{LHS,Renes,RoySuda,Heredia}. As shown in the Appendix, every $(k+1)$-subset of the resulting states remains antidistinguishable as long as the vectors $\ket{\varphi_i}$ satisfy a restricted isometry property~\cite{CandesTao,Baraniuk}, which holds in particular whenever their pairwise overlaps are at most of order $1/k$. Corollary~\ref{cor:perstate} then gives $\mwc\le\frac{k-1}{n-1}$, while every pair has $\wq\ge1-O(k^{-1/2})$. We consider explicit codes built from mutually unbiased bases~\cite{Ivanovic,WoottersFields}, which give $\mwc=O(d^{-3/2})$ with $\wq\ge1-O(d^{-1/4})$, as well as two existential constructions: greedy codes~\cite{Gilbert,ConwaySloane} and random frames~\cite{CandesTao,Baraniuk}. For random frames at fixed $k$, the dimension grows only logarithmically with the number of states and $\mwc$ decays exponentially with the dimension; letting $k\approx\sqrt d$ yields simultaneously $\wq\ge1-O(d^{-1/4})$ and $\mwc\le e^{-\Omega(\sqrt d)}$. Table~\ref{tab:compare} summarizes the scaling of all constructions.

\section*{Conclusion}
We have derived three noise-robust inequalities that bound the
epistemic overlap of quantum states by operational quantities. They imply
that, in every ontological model reproducing quantum theory, the mean
epistemic overlap can vanish while the quantum overlap of every pair tends to
unity. With low-overlap spherical codes and random frames, the dimension required grows
only logarithmically in the number of states, and the epistemic overlap
decays exponentially in the dimension. Conversely, no finite set of states and no fixed dimension can achieve this. Every finite set admits a model with $\wc\ge\wq/(n-1)$, so the $1/n$ decay of our bounds is optimal, and in each dimension $d$ a single model gives $\wc\ge\frac7{16}(1-\frac2\pi)$ to all pairs with $1-\wq\le1/(4\pi d^{3/2})$. 

A few questions remain open. First, our constructions reach $1-\wq=O(d^{-1/4})$, or $O(\sqrt{\ln d/d})$ with a polynomially decaying $\mwc$, whereas Theorem~\ref{thm:fixeddim} excludes only $1-\wq\le1/(4\pi d^{3/2})$. Thus, the optimal rate at which $(\wq-\mwc)$ can approach unity as a function of $d$ is open. Second, it remains to be seen whether more general measures of epistemic overlap~\cite{rad} allow $(\wq-\wc)$ to approach unity faster. Third, the pointwise inequalities behind Theorems~\ref{thm:first}--\ref{thm:second} use only the structure of ontological models, and quantum theory enters only through the operational quantities $\Dq n$, $\EQ(S)$ and $\Tr(W_i)_+$. The same inequalities therefore hold for preparations in more general operational theories, such as generalized probabilistic theories (GPTs)~\cite{Hardy5axioms,BarrettGPT}, and it would be interesting to study what they imply for GPT states.
As fundamental no-go results often find applications in quantum information, we expect these results to be useful for demonstrating quantum advantage over classical models.

\subsection*{Acknowledgment}
DS thanks Anubhav Chaturvedi for helpful discussions.

\subsection*{AI statement}
This work was initiated well before the use of AI tools. AI assistance was employed only during the final stage, specifically for obtaining the results presented in Theorems~\ref{thm:second},~\ref{thm:equi},~\ref{thm:fixeddim}, the ``Low-Dimensional Constructions of quantum states" section and for language editing.


\bibliography{ref}


\appendix

\section*{Appendix}

\subsection*{Proof of Theorem~\ref{thm:first}}\label{app:thm1}

All our bounds rest on a pointwise analysis of the vector
$\va=(\mu_1^\lambda,\dots,\mu_n^\lambda)$ at a fixed ontic state $\lambda$.

\begin{lemma}[Layer identities]\label{lem:layers}
Let $\va=(a_1,\dots,a_n)\in\mathbb R^n_{\ge0}$ with entries sorted as
$a_{(1)}\ge a_{(2)}\ge\cdots\ge a_{(n)}$, and set $a_{(n+1)}=0$. Let
$c_t=a_{(t)}-a_{(t+1)}\ge0$, let $T_t\subseteq[n]$ be the set of indices of
the $t$ largest entries, and let
$\vone_t\in\{0,1\}^n$ be its indicator vector, $(\vone_t)_i=1$ if
$i\in T_t$ and $0$ otherwise. Then $\va=\sum_{t=1}^nc_t\vone_t$ and, for
every $S\subseteq[n]$,
\be\label{eq:minS}
  \min_{i\in S}a_i=\sum_{t:\,S\subseteq T_t} c_t .
\ee
Consequently, for $1\le m\le n$,
\be\label{eq:layer}
\Omega_m(\va):=\sum_{\substack{S\subseteq[n]\\|S|=m}}\min_{i\in S}a_i
  =\sum_{t=1}^nc_t\binom tm ,
\ee
where the sum runs over all subsets $S$ of $[n]$ with $|S|=m$. In particular
$\sum_ia_i=\sum_tc_t\,t$, $\sum_{i<j}\min\{a_i,a_j\}=\sum_tc_t\binom t2$, and
$\max_ia_i=\sum_tc_t$.
\end{lemma}
\begin{proof}
As mentioned in the statement, we first order the indices so that
the entries appear in non-increasing order. We call the position of index
$i$ in this order its rank $r_i\in[n]$, so that
\be\label{eq:rank}
  a_i=a_{(r_i)} ,
\ee
and the map $i\mapsto r_i$ is a bijection of $[n]$. By construction,
$T_t=\{i:\,r_i\le t\}$ consists of the $t$ indices of smallest rank, i.e.,
of the $t$ largest entries, and $|T_t|=t$.

Since $c_t=a_{(t)}-a_{(t+1)}$ and $a_{(n+1)}=0$, for
every $r\in[n]$
\be\label{eq:telescope}
  \sum_{t=r}^{n}c_t=\bigl(a_{(r)}-a_{(r+1)}\bigr)+\cdots
  +\bigl(a_{(n)}-a_{(n+1)}\bigr)=a_{(r)} ,
\ee
because all intermediate terms cancel. Moreover, $c_t\ge0$ because the
entries are sorted in non-increasing order and $a_{(n)}\ge0=a_{(n+1)}$.
Ties among the entries simply produce some vanishing $c_t$.

The $i$-th component of
$\sum_tc_t\vone_t$ collects the weights $c_t$ of all layers containing
$i$. Since $i\in T_t$ holds if and only if $t\ge r_i$,
Eqs.~\eqref{eq:telescope} and~\eqref{eq:rank} give
\be
  \Bigl(\sum_{t=1}^nc_t\vone_t\Bigr)_i=\sum_{t=r_i}^{n}c_t=a_{(r_i)}=a_i ,
\ee
which proves $\va=\sum_tc_t\vone_t$. In words, $\va$ is a stack of flat
layers: the layer $\vone_t$ covers the $t$ largest entries and has height
$c_t$.

Let $S\subseteq[n]$ be nonempty and let
$r_S=\max_{i\in S}r_i$ be the largest rank occurring in $S$. Since larger
rank means smaller entry, the minimum over $S$ is attained at the element
of rank $r_S$, so $\min_{i\in S}a_i=a_{(r_S)}$. On the other hand,
$S\subseteq T_t$ holds if and only if every element of $S$ has rank at
most $t$, i.e., if and only if $t\ge r_S$. Using Eq.~\eqref{eq:telescope},
\be
  \min_{i\in S}a_i=a_{(r_S)}=\sum_{t=r_S}^{n}c_t
  =\sum_{t:\,S\subseteq T_t}c_t ,
\ee
which is Eq.~\eqref{eq:minS}. Thus a layer contributes to the minimum over
$S$ precisely when it covers all of $S$.

Summing Eq.~\eqref{eq:minS} over
all $S\subseteq[n]$ with $|S|=m$ and exchanging the order of summation,
\be
  \Omega_m(\va)=\sum_{\substack{S\subseteq[n]\\|S|=m}}
  \;\sum_{t:\,S\subseteq T_t}c_t
  =\sum_{t=1}^nc_t\,
  \Bigl|\bigl\{S\subseteq T_t:\,|S|=m\bigr\}\Bigr| .
\ee
For each $t$, the weight $c_t$ is counted once for every $m$-element
subset of $T_t$. Since $|T_t|=t$, there are $\binom tm$ such subsets (with
$\binom tm=0$ for $t<m$), which proves Eq.~\eqref{eq:layer}.

For $m=1$ the subsets are singletons
$S=\{i\}$, whose minimum is $a_i$, and $\binom t1=t$; hence
$\sum_ia_i=\sum_tc_t\,t$. For $m=2$ the subsets are pairs $\{i,j\}$, and
$\binom t2$ counts the pairs within $T_t$; hence
$\sum_{i<j}\min\{a_i,a_j\}=\sum_tc_t\binom t2$. Finally,
$\max_ia_i=a_{(1)}=\sum_{t=1}^nc_t$ by Eq.~\eqref{eq:telescope} with
$r=1$.
\end{proof}

\begin{proof}[Proof of Theorem~\ref{thm:first}]
We first show that every $\va\in\mathbb R^n_{\ge0}$ satisfies
\be\label{eq:P1}
  \sum_{i<j}\min\{a_i,a_j\}\le\frac k2\Bigl(\sum_ia_i-\max_ia_i\Bigr)
  +\frac k2\,\Omega_{k+1}(\va).
\ee
By Lemma~\ref{lem:layers}, Eq.~\eqref{eq:P1} reads
\be\label{eq:P1layers}
  \sum_tc_t\binom t2\le\sum_tc_t\Bigl[\frac k2(t-1)
  +\frac k2\binom t{k+1}\Bigr].
\ee
Both sides of Eq.~\eqref{eq:P1} are therefore linear combinations of the
same nonnegative weights $c_t$. Since $c_t\ge0$, it suffices to prove the
inequality separately for each layer, i.e.,
\be\label{eq:layer1}
  \binom t2\le\frac k2(t-1)+\frac k2\binom t{k+1}\qquad(t\ge1);
\ee
multiplying Eq.~\eqref{eq:layer1} by $c_t$ and summing over $t$ then gives
Eq.~\eqref{eq:P1layers}. Conversely, choosing $\va=\vone_T$, the indicator vector of a set $T$ with $|T|=t$,
isolates a single layer, so Eq.~\eqref{eq:layer1} is also necessary and no
generality is lost.

For $t\le k$ we have $\binom t{k+1}=0$ and
$\binom t2=\frac t2(t-1)\le\frac k2(t-1)$. For $t\ge k+1$,
Eq.~\eqref{eq:layer1} is equivalent to $r(t)\le\frac k2$, where
\be
  r(t)=\frac{\binom t2-\frac k2(t-1)}{\binom t{k+1}}
  =\frac{(t-1)(t-k)}{2\binom t{k+1}} .
\ee
Using $\binom{t+1}{k+1}=\frac{t+1}{t-k}\binom t{k+1}$ we find
\be
  \frac{r(t+1)}{r(t)}=\frac{t(t+1-k)}{(t-1)(t+1)}\le1
  \iff t(k-1)\ge1,
\ee
which always holds. Hence $r(t)\le r(k+1)=\frac k2$ for all $t\ge k+1$.

We now set $a_i=\mu_i^\lambda$ in Eq.~\eqref{eq:P1} and integrate over
$\La$. The normalization gives $\int\sum_i\mu_i^\lambda d\lambda=n$, Lemma~\ref{lem:excl} gives $\int\max_i\mu_i^\lambda d\lambda \ge
n\Dq n$, and 
\be 
\int\Omega_{k+1}(\va)\,d\lambda = \sum_{|S|=k+1}\OmC(S)\le (k+1) \sum_{|S|=k+1} \EQ(S).
\ee 
This proves Eq.~\eqref{eq:T1b}. Note both constants in Eq.~\eqref{eq:P1} are optimal, since Eq.~\eqref{eq:layer1}
holds with equality at $t=k+1$. 
\end{proof}

\subsection*{Proof of Theorem~\ref{thm:perstate}}\label{app:perstate}

\begin{proof}[Proof of Theorem~\ref{thm:perstate}]
We first show that every $\va\in\mathbb R^n_{\ge0}$ satisfies
\be\label{eq:perstate1}
  \sum_{j\ne i}\min\{a_i,a_j\}\le(k-1)\,a_i+\sum_{\substack{S\ni i\\|S|=k+1}}\min_{l\in S}a_l .
\ee
Write $\va=\sum_tc_t\vone_t$ as in Lemma~\ref{lem:layers}. By Eq.~\eqref{eq:minS}, each term on both sides collects the weights $c_t$ of the layers $T_t$ that contain the relevant subset. Since every such subset contains $i$, only layers with $i\in T_t$ contribute. Given $i\in T_t$, there are $t-1$ choices of $j\in T_t\setminus\{i\}$ and $\binom{t-1}k$ subsets $S\subseteq T_t$ with $S\ni i$ and $|S|=k+1$. Hence
\begin{align}
  \sum_{j\ne i}\min\{a_i,a_j\}&=\sum_{t:\,i\in T_t}c_t\,(t-1),\qquad a_i=\sum_{t:\,i\in T_t}c_t,\nonumber\\
  \sum_{\substack{S\ni i\\|S|=k+1}}\min_{l\in S}a_l&=\sum_{t:\,i\in T_t}c_t\binom{t-1}k .
\end{align}
As in the proof of Theorem~\ref{thm:first}, since $c_t\ge0$ it suffices to prove $t-1\le(k-1)+\binom{t-1}k$ for every $t\ge1$. For $t\le k$ this holds because $t-1\le k-1$. For $t=k+1$ both sides equal $k$. Increasing $t$ by one raises the left-hand side by $1$ and the right-hand side by $\binom{t-1}{k-1}\ge1$, so the inequality holds for all $t\ge k+1$ by induction.

We now set $a_l=\mu_l^\lambda$ and integrate over $\La$. Using $\int\mu_i^\lambda d\lambda=1$, $\int\min_{l\in S}\mu_l^\lambda d\lambda=\OmC(S)$, and Lemma~\ref{lem:excl}, we obtain Eq.~\eqref{eq:perstate}.
\end{proof}

\subsection*{Proof of Theorem~\ref{thm:second}}\label{app:thm2}

The proof of this theorem rests on Lemma \ref{lem:layers} and the following lemma introduced below.
\begin{lemma}[Two-outcome discrimination]\label{lem:twooutcome}
For every $w=(w_1,w_2,\cdots,w_n)\in\mathbb R^n$ and every ontological model,
\be \label{lemm_3_eq}
  \int_\La\Bigl(\sum_iw_i\mu_i^\lambda\Bigr)_{\!+}d\lambda
  \ge\Tr\Bigl[\Bigl(\sum_iw_i\ket{\psi_i}\bra{\psi_i}\Bigr)_{\!+}\Bigr],
\ee
where for any $x\in \mathbb{R}$, $x_+=\max(x,0)$ and for any Hermitian operator $A$, $A_+=\Pi_+A$, where $\Pi_+$ is the projector onto its positive eigenspace.
\end{lemma}

\begin{proof}
Consider an operator $W=\sum_iw_i\ket{\psi_i}\bra{\psi_i}$, and let $\Pi_+$ be the projector onto
its positive eigenspace, and let $\xi_{\Pi_+}(\lambda)\in[0,1]$ be the response
function of $\Pi_+$. Then, it follows from the definition of ontological models that, $\Tr W_+=\sum_iw_i\bra{\psi_i}\Pi_+\ket{\psi_i}
=\int_\Lambda\xi_{\Pi_+}\sum_iw_i\mu_i^\lambda d\lambda$. Now, for any $x\in\mathbb{R}$, $x\leq x_+$ which implies that for every $\lambda\in\Lambda$, $\sum_i w_i\mu_i^\lambda \leq (\sum_i w_i\mu_i^\lambda)_+$, and since $0\leq\xi_{\Pi_+}(\lambda)\leq 1$, we have $\Tr(W_+)=\int_\Lambda\xi_{\Pi_+}\sum_iw_i\mu_i^\lambda d\lambda\leq \int_\Lambda(\sum_i w_i\mu_i^\lambda)_+d\lambda$ which is the same as \eqref{lemm_3_eq}.
\end{proof}

\begin{proof}[Proof of Theorem~\ref{thm:second}]
Consider a vector $\va=(a_1,a_2,\cdots a_n)\in \mathbb{R}^n_{\geq0}$, as is done in the proof of Theorem \ref{thm:first}. Also, consider a family of functions $\{f_i\}_i$ where each $f_i: \mathbb{R}^n_{\geq0}\rightarrow \mathbb{R}$ such that $f_i(\va)=(a_i-\beta\sum_{j\ne i}a_j)_+$. We first show that every
$\va\in\mathbb R^n_{\ge0}$ satisfies
\begin{multline}\label{eq:P2}
  \sum_{i<j}\min\{a_i,a_j\}\le\frac{k-1}2\Bigl[\sum_ia_i-\sum_if_i(\va)\Bigr]\\
  +\frac{k+1}2\,\Omega_{k+1}(\va).
\end{multline}
To achieve this, we express $\va=\sum_tc_t\vone_t$ as in Lemma~\ref{lem:layers}. The left-hand
side, $\sum_ia_i$, and $\Omega_{k+1}(\va)$ are linear in the weights $\{c_t\}_t$.
Each $f_i$ is convex and positively homogeneous, hence subadditive, so
$f_i(\va)\le\sum_tc_tf_i(\vone_t)$. The right-hand side of
Eq.~\eqref{eq:P2} is therefore at least $\sum_tc_tR_t$ with
\be
  R_t=\frac{k-1}2\Bigl[t-F_t\Bigr]+\frac{k+1}2\binom t{k+1},\quad
  F_t=\sum_if_i(\vone_t).
\ee
The left-hand side can, of course be expressed as $\sum_t c_t \binom{t}{2}$. Thus, just like the proof of Theorem \ref{thm:first} it suffices to show $\binom t2\le R_t$ for every $t\ge1$.\\

Before that, however, it is beneficial to derive the explicit form of $F_t$. Note that for $i\in T_t$ we have $f_i(\vone_t)=\bigl(1-\frac{t-1}{k-1}\bigr)_+$, and
for $i\notin T_t$ we have $f_i(\vone_t)=(-\beta t)_+=0$. Thus, only $t$ terms contribute to $F_t$, hence
$F_t=t\bigl(1-\frac{t-1}{k-1}\bigr)_+$.

Now, we divide the allowed range of $t$ into two parts, $t\leq k$ and $t\geq k+1$. First consider the case $t\leq k$ which implies that $\frac{t-1}{k-1}\le1$ and $F_t=\frac{t(k-t)}{k-1}$, so
$\frac{k-1}2(t-F_t)=\frac{t(t-1)}2=\binom t2$, while $\binom t{k+1}=0$; thus the
inequality becomes an equality with $R_t=\binom{t}{2}$.

If $t\ge k+1$, then $t-1\ge k>k-1$, so $1-\frac{t-1}{k-1}<0$ and
$f_i(\vone_t)=0$ also for $i\in T_t$; thus $F_t$ vanishes entirely, that is, $F_t=0$ and hence
$R_t=\frac{(k-1)t}2+\frac{k+1}2\binom t{k+1}$. The required inequality that results in
$\binom t2\le R_t$ becomes
\be
  \frac{t(t-1)}2-\frac{(k-1)t}2=\frac{t(t-k)}2\le\frac{k+1}2\binom t{k+1}.
\ee
To see that the above inequality holds good, we construct $q(t)=t(t-k)/\binom{t}{k+1}$. Using $q(t)$, the required inequality is simply $q(t)\leq k+1$. First notice that at $t=k+1$ we have
$q(k+1)=k+1$. All we need to show is that $q(t)$ is a decreasing funtion. Using $\binom{t+1}{k+1}=\frac{t+1}{t-k}\binom t{k+1}$,
\be
  \frac{q(t+1)}{q(t)}=\frac{(t+1)(t+1-k)}{t(t-k)}\cdot\frac{t-k}{t+1}
  =\frac{t+1-k}t\le1 ,
\ee
so $q(t)\le q(k+1)=k+1$ for all $t\ge k+1$. This proves Eq.~\eqref{eq:P2}.

To arrive at \eqref{eq:T3}, we write $W_i$ as $W_i=\sum_k w^k_i \ket{\psi_k}\bra{\psi_k}$ where each $w^k_i=\delta_{ik}+(\delta_{ik}-1)\beta$, set $a_i=\mu_i^\lambda$ and integrate \eqref{eq:P2}. Lemma~\ref{lem:twooutcome}
implies that $\int f_i(\va)\,d\lambda\ge
\Tr(W_i)_+$ for each $i$, and $\int\Omega_{k+1}(\va)\,d\lambda=
\sum_{|S|=k+1}\OmC(S)$. Lemma~\ref{lem:excl} allows us to bound $\OmC(S)\leq (k+1)E^Q(S)$ which results in Eq.~\eqref{eq:T3}.
And finally, to see why the non-zero eigenvalues of $W_i$ and $D^{(i)}G$ coincide, notice that  $W_i=\Psi D^{(i)}\Psi^\dagger$ with
$\Psi=[\ket{\psi_1},\dots,\ket{\psi_n}]$.  It is a well known fact that  matrices of the form $VHV^\dagger$ and $HV^\dagger V$ share the same non-zero eigenvalues (given that $H$ is Hermitian), and so does $\Psi
D^{(i)}\Psi^\dagger$ and $ D^{(i)}\Psi^\dagger\Psi=D^{(i)}G$.
\end{proof}


\subsection*{Proof of Theorem~\ref{thm:equi}}

\begin{proof}[Proof of Theorem~\ref{thm:equi}]
The Gram matrix of the states is $G=(1-\gamma_k)\id+\gamma_kJ$, where $J$
is the all-ones matrix. Any $k+1$ of the states are equiangular with real
inner product $\gamma_k=\frac{(k+1)-2}{(k+1)-1}$, and are therefore
antidistinguishable by Example~3.3 of Ref.~\cite{JRS}. Corollary~\ref{cor:second}
thus applies with $\beta=\frac1{k-1}$ and gives
\be\label{eq:equistep}
\sum_{i<j}\wc(\psi_i,\psi_j)\le\frac{k-1}2\sum_{i=1}^n
  \bigl[1-\Tr(W_i)_+\bigr].
\ee

We now compute $\Tr(W_i)_+$. By the permutation symmetry of $G$ it is the
same for all $i$, so we take $i=1$. By Theorem~\ref{thm:second}, the
nonzero eigenvalues of $W_1$ are those of $DG$ with
$D=\mathrm{diag}(1,-\beta,\dots,-\beta)$. To figure out its eigenvalues, notice that we can decompose the $\mathbb{R}^n$ space into two orthogonal subspaces, one which has dimension $n-2$, and the other is two-dimensional. The $(n-2)$-dimensional
subspace has vectors $\{v:v_1=0,\sum_{j\ge2}v_j=0\}$ such that
$Gv=(1-\gamma_k)v$, and hence $DGv=-\beta(1-\gamma_k)v$, that is, $DG$ acts as a scalar in this subspace and it has a negative
eigenvalue. The remaining two-dimensional subspace is spanned by $\{e_1,u\}$ with $u=(1/\sqrt{n-1})\sum_{j\ge2}e_j$ (the vectors $\{e_i\}_i$ are column vectors with $1$ in the $i$th place, and $0$ otherwise) we have
$Ge_1=e_1+\gamma_ku$ and $Gu=\gamma_k(n-1)e_1+(1+\gamma_k(n-2))u$, so
$DG$ acts in the basis $\{e_1,u\}$ as
\be
  M=\begin{pmatrix}1&\gamma_k(n-1)\\
  -\beta\gamma_k&-\beta\bigl(1+\gamma_k(n-2)\bigr)\end{pmatrix}.
\ee
Its trace and determinant are $\tau=1-\beta(1+\gamma_k(n-2))$ and
$-\Delta$ with $\Delta=\beta(1-\gamma_k)(1+\gamma_k(n-1))>0$. Since
$\det M<0$, $M$ has exactly one positive eigenvalue
$\lambda_+=\frac12(\tau+\sqrt{\tau^2+4\Delta})$ and one negative
eigenvalue $\lambda_-$. Hence $\Tr(W_1)_+=\lambda_+$.

To bound $\lambda_+$ from below, consider the characteristic polynomial
$p(x)=x^2-\tau x-\Delta=(x-\lambda_+)(x-\lambda_-)$. A direct computation
gives
\begin{align}
  p(1-\gamma_k)&=(1-\gamma_k)\bigl[(1-\gamma_k)-\tau\bigr]-\Delta \nonumber \\
  &=-\gamma_k(1-\gamma_k)(1+\beta)\le0 .
\end{align}
Since $p$ is nonpositive only between its roots, $1-\gamma_k$ lies in
$[\lambda_-,\lambda_+]$, and therefore
\be
  \Tr(W_i)_+=\lambda_+\ge1-\gamma_k=\frac1k\quad\text{for all }i.
\ee
Inserting this into Eq.~\eqref{eq:equistep} yields
$\sum_{i<j}\wc\le\frac{k-1}2\,n\,\gamma_k=\frac{(k-1)^2n}{2k}$, and dividing
by $\binom n2=\frac{n(n-1)}2$ gives Eq.~\eqref{eq:equibound}.

The quantum overlap follows from $|\braket{\psi_i}{\psi_j}|=\gamma_k$ and
$1-\gamma_k^2=(2k-1)/k^2$. Finally, for $k_n=\lceil\sqrt n\,\rceil$ we
have $n\ge k_n+1$ for $n\ge3$, and
\be
  \mwc\le\frac{(k_n-1)^2}{k_n(n-1)}\le\frac{k_n}{n-1}
  \le\frac{\sqrt n+1}{n-1}\to0,
\ee
while $\wq=1-\sqrt{2k_n-1}/k_n\ge 1-\sqrt{2}n^{-\frac14}\to1$.
\end{proof}


\subsection*{Proof of Theorem~\ref{thm:finiteset}}\label{app:finiteset}

Throughout this and the next proof, $p_\psi(x)=\bra\psi M_x\ket\psi$ denotes the probability of outcome $x$ of a POVM $M=\{M_x\}_x$ on the state $\ket\psi$. We consider POVMs with finitely many outcomes; however, the arguments are unchanged for countably many outcomes, since all sums below converge absolutely. 
For an ontic state $\lambda$, $\delta_\lambda$ denotes the point mass at $\lambda$.

We first need one elementary fact that for any measurement, the outcome distributions of two pure states overlap at least as much as $\wq$.

\begin{lemma}\label{lem:classicalTV}
For any two pure states $\psi,\phi$ and any POVM $\{M_x\}_x$,
\be\label{eq:classicalTV}
\sum_x\min\{p_\psi(x),p_\phi(x)\}\;\ge\;\wq(\psi,\phi).
\ee
Moreover, the operator $\ket\psi\bra\psi-\ket\phi\bra\phi$ has eigenvalues $\pm\bigl(1-\wq(\psi,\phi)\bigr)$ and $0$.
\end{lemma}
\begin{proof}
Since $\min\{a,b\}=\frac12\bigl(a+b-|a-b|\bigr)$ and $\sum_xp_\psi(x)=\sum_xp_\phi(x)=1$,
\be\label{eq:minTV}
\sum_x\min\{p_\psi(x),p_\phi(x)\}=1-\frac12\sum_x\bigl|p_\psi(x)-p_\phi(x)\bigr|.
\ee
Let $\Delta=\ket\psi\bra\psi-\ket\phi\bra\phi$. It is Hermitian, its range lies in the span of $\ket\psi$ and $\ket\phi$ (so it has at most two nonzero eigenvalues), and $\Tr\Delta=0$. Hence its nonzero eigenvalues are $+\lambda$ and $-\lambda$ for some $\lambda\ge0$, and $\Delta=\lambda(\ket{e_+}\bra{e_+}-\ket{e_-}\bra{e_-})$ for orthonormal eigenvectors $\ket{e_\pm}$. To find $\lambda$, compute
\begin{align*}
2\lambda^2=\Tr\Delta^2&=\Tr\bigl(\ket\psi\bra\psi\bigr)^2+\Tr\bigl(\ket\phi\bra\phi\bigr)^2\\
&\quad-2\,|\braket\psi\phi|^2\\
&=2-2|\braket\psi\phi|^2,
\end{align*}
so $\lambda=\sqrt{1-|\braket\psi\phi|^2}=1-\wq(\psi,\phi)$. Now $p_\psi(x)-p_\phi(x)=\Tr(\Delta M_x)=\lambda\bigl(\bra{e_+}M_x\ket{e_+}-\bra{e_-}M_x\ket{e_-}\bigr)$. Both expectation values are nonnegative because $M_x\succeq0$, so
\be
|p_\psi(x)-p_\phi(x)|\le\lambda\bigl(\bra{e_+}M_x\ket{e_+}+\bra{e_-}M_x\ket{e_-}\bigr).
\ee
Summing over $x$ and using $\sum_xM_x=\id$ gives $\sum_x|p_\psi(x)-p_\phi(x)|\le2\lambda$. Inserting this into Eq.~\eqref{eq:minTV} gives $\sum_x\min\{p_\psi,p_\phi\}\ge1-\lambda=\wq(\psi,\phi)$.
\end{proof}

\begin{proof}[Proof of Theorem~\ref{thm:finiteset}]
We may assume $n\ge2$ and that the $\psi_i$ are distinct as rays (states that differ by a global phase are the same state). Distinct rays have $|\braket{\psi_i}{\psi_j}|<1$, hence $0\le\wq(\psi_i,\psi_j)<1$. Consequently, for every $i$,
\be\label{eq:sumwq}
0\le\sum_{j\ne i}\frac{\wq(\psi_i,\psi_j)}{n-1}<1,
\ee
because each of the $n-1$ terms is smaller than $\frac1{n-1}$.

\emph{Ontic state space.} $\La$ consists of
(a) one ``shared'' ontic state $c_{ij}$ for every unordered pair $\{i,j\}$ of indices, and
(b) one ``private'' ontic state for every pure state $\psi$ of $\mathbb C^d$, which we label by $\psi$ itself. Thus, $\delta_\psi$ is the point mass at the private ontic state $\psi$, as in the Beltrametti–Bugajski model~\cite{BB1995}.

For the states of the set, we take
\begin{align}
\mu_{\psi_i}&=\sum_{j\ne i}\frac{\wq(\psi_i,\psi_j)}{n-1}\,\delta_{c_{ij}}\nonumber\\
&\quad+\Bigl[1-\sum_{j\ne i}\frac{\wq(\psi_i,\psi_j)}{n-1}\Bigr]\delta_{\psi_i}.\label{eq:mui}
\end{align}
By Eq.~\eqref{eq:sumwq} all weights are nonnegative, and they sum to $1$, so $\mu_{\psi_i}$ is a probability measure. Every other pure state, $\psi \notin \{\psi_i\}_i$ is prepared deterministically in its private ontic state, $\mu_\psi=\delta_\psi$. Together with the Born-rule responses of Eq.~\eqref{eq:xipsi} below, this is exactly the Beltrametti--Bugajski model~\cite{BB1995,HarriganSpekkens} for all states outside the set. And the model is modified only for $\psi_1,\dots,\psi_n$.

\emph{Response functions.} Fix a POVM $M=\{M_x\}$. For a shared ontic state $c_{ij}$ with $\wq(\psi_i,\psi_j)>0$ we set
\be\label{eq:xic}
\xi(x|c_{ij},M)=\frac{\min\{p_{\psi_i}(x),p_{\psi_j}(x)\}}{\sum_{x'}\min\{p_{\psi_i}(x'),p_{\psi_j}(x')\}}.
\ee
The denominator is at least $\wq(\psi_i,\psi_j)>0$ by Lemma~\ref{lem:classicalTV}, so this is a well-defined probability distribution over $x$. If $\wq(\psi_i,\psi_j)=0$ (orthogonal states), the weight of $c_{ij}$ in Eq.~\eqref{eq:mui} vanishes, $c_{ij}$ is never prepared, and we let $\xi(\cdot|c_{ij},M)$ be any probability distribution. For the private ontic states we set
\begin{align}
\xi(x|\psi_i,M)&=\frac{p_{\psi_i}(x)-\sum_{j\ne i}\frac{\wq(\psi_i,\psi_j)}{n-1}\,\xi(x|c_{ij},M)}{1-\sum_{j\ne i}\frac{\wq(\psi_i,\psi_j)}{n-1}},\label{eq:xil}\\
\xi(x|\psi,M)&=p_\psi(x)\qquad\text{for }\psi\notin\{\psi_1,\dots,\psi_n\}.\label{eq:xipsi}
\end{align}
The denominator in Eq.~\eqref{eq:xil} is positive by Eq.~\eqref{eq:sumwq}. Note that the response functions depend on the measurement $M$; this is allowed in an ontological model.

The distributions in Eqs.~\eqref{eq:xic} and~\eqref{eq:xipsi} are clearly valid. For Eq.~\eqref{eq:xil} we must check that the numerator is nonnegative. Take $j\ne i$ with $\wq(\psi_i,\psi_j)>0$. Since the denominator in Eq.~\eqref{eq:xic} is at least $\wq(\psi_i,\psi_j)$, and $\min\{p_{\psi_i}(x),p_{\psi_j}(x)\}\le p_{\psi_i}(x)$,
\begin{align}
\frac{\wq(\psi_i,\psi_j)}{n-1}\,\xi(x|c_{ij},M)&\le\frac{\min\{p_{\psi_i}(x),p_{\psi_j}(x)\}}{n-1}\nonumber\\
&\le\frac{p_{\psi_i}(x)}{n-1}.
\end{align}
For $j$ with $\wq(\psi_i,\psi_j)=0$ the left-hand side is $0$, so the same bound holds. Summing over the $n-1$ values of $j\ne i$,
\be\label{eq:key}
\sum_{j\ne i}\frac{\wq(\psi_i,\psi_j)}{n-1}\,\xi(x|c_{ij},M)\le p_{\psi_i}(x)\qquad\text{for every }x,
\ee
so the numerator in Eq.~\eqref{eq:xil} is nonnegative. Summing the numerator over $x$ gives $1-\sum_{j\ne i}\wq(\psi_i,\psi_j)/(n-1)$, which equals the denominator. Hence $\xi(\cdot|\psi_i,M)$ is a probability distribution.

\emph{Born rule.} For $\psi=\psi_i$, by Eqs.~\eqref{eq:mui} and~\eqref{eq:xil},
\begin{align}
\int_\La\xi(x|\lambda,M)\,d\mu_{\psi_i}&=\sum_{j\ne i}\frac{\wq(\psi_i,\psi_j)}{n-1}\,\xi(x|c_{ij},M)\nonumber\\
&\quad+\Bigl[1-\sum_{j\ne i}\frac{\wq(\psi_i,\psi_j)}{n-1}\Bigr]\xi(x|\psi_i,M)\nonumber\\
&=p_{\psi_i}(x).
\end{align}
For every other pure state, $\int\xi(x|\lambda,M)\,d\mu_\psi=\xi(x|\psi,M)=p_\psi(x)$ by Eq.~\eqref{eq:xipsi}. Hence the model reproduces the Born rule for all pure states and all POVMs.

\emph{Epistemic overlap.} By Eq.~\eqref{eq:mui}, both $\mu_{\psi_i}$ and $\mu_{\psi_j}$ put the same mass $\wq(\psi_i,\psi_j)/(n-1)$ on the shared ontic state $c_{ij}$, and all masses are nonnegative. Therefore
\begin{align}
\wc(\psi_i,\psi_j)&=\int_\La\min\{\mu_{\psi_i},\mu_{\psi_j}\}\nonumber\\
&\ge\min\bigl\{\mu_{\psi_i}(c_{ij}),\mu_{\psi_j}(c_{ij})\bigr\}=\frac{\wq(\psi_i,\psi_j)}{n-1}.
\end{align}
Finally, a non-orthogonal pair has $|\braket{\psi_i}{\psi_j}|>0$, hence $\wq(\psi_i,\psi_j)>0$ and $\wc(\psi_i,\psi_j)>0$.
\end{proof}

\subsection*{Proof of Theorem~\ref{thm:fixeddim}}\label{app:fixeddim}

The idea is to let all states in a small neighbourhood (a ``cap'') of the state space share ontic states. We measure distances by $1-\wq(\psi,\phi)=\sqrt{1-|\braket\psi\phi|^2}$, and for a pure state $\chi$ and $0\le s\le1$ we define the cap
\be
B(\chi,s)=\{\psi:\ 1-\wq(\psi,\chi)\le s\}.
\ee
Since $\wq$ is symmetric, $\psi\in B(\chi,s)$ if and only if $\chi\in B(\psi,s)$. We first collect three facts.

\begin{lemma}[Triangle inequality]\label{lem:triangle}
For pure states $\psi,\phi,\chi$,
\be
1-\wq(\psi,\chi)\le\bigl[1-\wq(\psi,\phi)\bigr]+\bigl[1-\wq(\phi,\chi)\bigr].
\ee
\end{lemma}
\begin{proof}
For a Hermitian operator $A=\sum_l\lambda_l\ket{v_l}\bra{v_l}$ let $\|A\|_1=\sum_l|\lambda_l|$. For any operator $E$ with $-\id\preceq E\preceq\id$ we have $|\bra{v_l}E\ket{v_l}|\le1$, so $\Tr(AE)=\sum_l\lambda_l\bra{v_l}E\ket{v_l}\le\|A\|_1$, with equality for $E=\sum_l{\rm sign}(\lambda_l)\ket{v_l}\bra{v_l}$. Hence $\|A\|_1=\max_{-\id\preceq E\preceq\id}\Tr(AE)$, and therefore $\|A+B\|_1\le\|A\|_1+\|B\|_1$, since the maximum of a sum is at most the sum of the maxima. By Lemma~\ref{lem:classicalTV}, $\|\ket\psi\bra\psi-\ket\phi\bra\phi\|_1=2\bigl[1-\wq(\psi,\phi)\bigr]$. Applying the triangle inequality to $\ket\psi\bra\psi-\ket\chi\bra\chi=(\ket\psi\bra\psi-\ket\phi\bra\phi)+(\ket\phi\bra\phi-\ket\chi\bra\chi)$ and dividing by $2$ proves the claim.
\end{proof}

To spread an ontic state uniformly over a cap we need a notion of volume on the set of pure states. Let $\sigma$ be the uniform probability measure on the pure states of $\mathbb C^d$, i.e., the unique probability measure that is invariant under all unitaries, $\sigma(UA)=\sigma(A)$. It is the normalized Fubini--Study volume~\cite{BZbook}. Concretely, $\sigma(A)$ is the probability that a pure state drawn uniformly at random (e.g.\ $\ket g/\|g\|$ with $\ket g$ a vector of independent standard complex Gaussians) lies in the set $A$. In particular, $\sigma\bigl(B(\chi,s)\bigr)$ is the \emph{fraction} of all pure states that lie in the cap $B(\chi,s)$, i.e., the normalized volume of the cap.

\begin{lemma}[Volume of a cap~\cite{Wootters1990,BZbook}]\label{lem:capvolume}
For every pure state $\chi$ and $0\le s\le1$, $\sigma\bigl(B(\chi,s)\bigr)=s^{2(d-1)}$.
\end{lemma}
\begin{proof}
For a uniformly random pure state $\psi$, the overlap $u=|\braket\chi\psi|^2$ with any fixed $\chi$ has the probability density $(d-1)(1-u)^{d-2}$ on $[0,1]$~\cite{Wootters1990,BZbook}. Since $1-\wq(\psi,\chi)\le s$ if and only if $u\ge1-s^2$,
\be
\sigma\bigl(B(\chi,s)\bigr)=\int_{1-s^2}^1(d-1)(1-u)^{d-2}\,du=s^{2(d-1)}.
\ee
Equivalently, the Fubini--Study volume of a ball of radius $\vartheta$ in $\mathbb{C}P^{d-1}$ is $\sin^{2(d-1)}\vartheta$ times the total volume~\cite{BZbook}, with $\sin\vartheta=s$. This is the same fact as the cap measure used for the greedy codes, Eq.~\eqref{eq:greedy}, with $\varepsilon^2=1-s^2$.
\end{proof}

The key estimate is that all states in a cap have outcome distributions with a large common part, for every measurement.

\begin{lemma}[Common part of a cap]\label{lem:capcommon}
Let $\chi$ be a pure state, $0<s<1$, and $\{M_x\}$ any finite-outcome POVM. Then
\be\label{eq:capcommon}
\sum_x\min_{\psi\in B(\chi,s)}p_\psi(x)\;\ge\;1-s^2-2s\sqrt{d-1}.
\ee
For $s=\frac1{4\sqrt d}$ the right-hand side exceeds $\frac{15}{32}>\frac7{16}$.
\end{lemma}
\begin{proof}
The minima exist because $B(\chi,s)$ is closed and bounded (hence compact) and $\psi\mapsto p_\psi(x)$ is continuous. Let $P=\id-\ket\chi\bra\chi$ be the projector onto the orthogonal complement of $\ket\chi$, which has dimension $d-1$. Fix an outcome $x$ and write $a_x=\bra\chi M_x\ket\chi$ and $c_x=\Tr(PM_x)$; both are nonnegative.

Take $\psi\in B(\chi,s)$ and let $t=1-\wq(\psi,\chi)\le s$, so that $|\braket\chi\psi|=\sqrt{1-t^2}$. Choosing the phase of $\ket\psi$ such that $\braket\chi\psi=\sqrt{1-t^2}$, the component of $\ket\psi$ orthogonal to $\ket\chi$ has norm $t$, so we can write
\be
\ket\psi=\sqrt{1-t^2}\,\ket\chi+t\,\ket{\chi'},
\ee
with $\ket{\chi'}$ a unit vector orthogonal to $\ket\chi$ (if $t=0$, any such vector). Expanding,
\begin{align}
p_\psi(x)&=(1-t^2)\,a_x+t^2\,b_x\nonumber\\
&\quad+2t\sqrt{1-t^2}\,{\rm Re}\bra\chi M_x\ket{\chi'},
\end{align}
where $b_x=\bra{\chi'}M_x\ket{\chi'}\ge0$. For a positive semidefinite $M_x$, the Cauchy--Schwarz inequality applied to the vectors $M_x^{1/2}\ket\chi$ and $M_x^{1/2}\ket{\chi'}$ gives $|\bra\chi M_x\ket{\chi'}|\le\sqrt{a_xb_x}$. Dropping the nonnegative term $t^2b_x$ and using $\sqrt{1-t^2}\le1$,
\begin{align}
p_\psi(x)&\ge(1-t^2)\,a_x-2t\sqrt{a_xb_x}\nonumber\\
&\ge(1-s^2)\,a_x-2s\sqrt{a_x\,c_x}.\label{eq:capstep}
\end{align}
In the last step we used $t\le s$ and $b_x\le c_x$. The latter holds because $\ket{\chi'}$ is a unit vector in the range of $P$, so $b_x=\bra{\chi'}PM_xP\ket{\chi'}$ is at most the largest eigenvalue of the positive semidefinite operator $PM_xP$, which is at most its trace $\Tr(PM_xP)=\Tr(PM_x)=c_x$.

The right-hand side of Eq.~\eqref{eq:capstep} does not depend on $\psi$, so it is also a lower bound on $\min_{\psi\in B(\chi,s)}p_\psi(x)$. Summing over $x$, and using $\sum_xa_x=\bra\chi\id\ket\chi=1$, $\sum_xc_x=\Tr P=d-1$ and the Cauchy--Schwarz inequality $\sum_x\sqrt{a_xc_x}\le(\sum_xa_x)^{1/2}(\sum_xc_x)^{1/2}=\sqrt{d-1}$, we obtain Eq.~\eqref{eq:capcommon}. For $s=1/(4\sqrt d)$ and $d\ge2$ we have $s^2=1/(16d)\le1/32$ and $2s\sqrt{d-1}=\frac12\sqrt{(d-1)/d}<\frac12$, so the right-hand side exceeds $1-\frac1{32}-\frac12=\frac{15}{32}$.
\end{proof}

\begin{proof}[Proof of Theorem~\ref{thm:fixeddim}]
Fix $d\ge2$ and set
\be
s=\frac1{4\sqrt d},\quad q=\frac7{16},\quad V=\sigma\bigl(B(\chi,s)\bigr)=s^{2(d-1)},
\ee
where, by Lemma~\ref{lem:capvolume}, the cap volume $V$ is the same for every $\chi$.

\emph{Ontic state space.} $\La=\Xi\sqcup\Xi'$ consists of two copies of the set of pure states: ``centre'' ontic states $\chi\in\Xi$, on which we use the measure $\sigma$, and one ``private'' ontic state for every pure state $\psi$, which we label by $\psi$ itself, so that $\delta_\psi$ is the point mass at the private ontic state of $\psi$. The private part alone is the ontic state space of the Beltrametti--Bugajski model~\cite{BB1995,HarriganSpekkens}, in which each pure state $\psi$ is prepared in the ontic state $\psi$ and the response functions are given by the Born rule, $\xi(x|\psi,M)=p_\psi(x)$. Our model uses this ontic state space with weight $1-q$, adds the shared centre ontic states with weight $q$, and modifies the responses of the private ontic states so that the Born rule is still reproduced.

For every pure state $\psi$ we take
\begin{align}
\mu_\psi&=q\,\nu_\psi+(1-q)\,\delta_\psi,\label{eq:mucap}\\
\nu_\psi(A)&=\frac{\sigma\bigl(A\cap B(\psi,s)\bigr)}{V}\qquad(A\subseteq\Xi).\nonumber
\end{align}
In words, when $\psi$ is prepared, then with probability $q$ the system is assigned a centre ontic state $\chi$ drawn uniformly at random from the cap $B(\psi,s)$ of centres close to $\psi$, and with probability $1-q$ it is assigned the private ontic state $\psi$. Indeed, $\nu_\psi(A)$ is the fraction of the cap $B(\psi,s)$ that lies in the set $A$ of centres: it vanishes if $A$ does not meet the cap, and $\nu_\psi(\Xi)=\sigma(B(\psi,s))/V=1$, so $\nu_\psi$ is a probability measure. Its density with respect to $\sigma$ is
\be\label{eq:gpsi}
g_\psi(\chi)=\begin{cases}1/V,&\chi\in B(\psi,s),\\0,&\text{otherwise},\end{cases}
\ee
i.e., $\nu_\psi(A)=\int_Ag_\psi\,d\sigma$.

\emph{Response functions.} Fix a finite-outcome POVM $M=\{M_x\}$. For a centre $\chi$ define
\begin{align}
m_\chi(x)&=\min_{\psi\in B(\chi,s)}p_\psi(x),\qquad s_\chi=\sum_xm_\chi(x),\nonumber\\
\xi(x|\chi,M)&=\frac{m_\chi(x)}{s_\chi}.\label{eq:capresp}
\end{align}
By Lemma~\ref{lem:capcommon}, $s_\chi>\frac{15}{32}>q>0$, so $\xi(\cdot|\chi,M)$ is a probability distribution. For the private ontic state of $\psi$,
\be\label{eq:capprivate}
\xi(x|\psi,M)=\frac{p_\psi(x)-q\int_\Xi\xi(x|\chi,M)\,d\nu_\psi(\chi)}{1-q}.
\ee
The integral is well defined because $\chi\mapsto m_\chi(x)$ is continuous: for a unitary $U$ we have $B(U\chi,s)=U\,B(\chi,s)$ (unitaries preserve $\wq$), so $m_{U\chi}(x)$ is the minimum of $\bra\psi U^\dagger M_xU\ket\psi$ over $\psi\in B(\chi,s)$, which differs from $m_\chi(x)$ by at most $\|U^\dagger M_xU-M_x\|\le2\|U-\id\|$; and every $\chi'$ close to $\chi$ can be written as $U\chi$ with $U$ close to $\id$.

Every centre $\chi$ with $g_\psi(\chi)>0$ satisfies $\chi\in B(\psi,s)$, i.e., $\psi\in B(\chi,s)$. For such $\chi$,
\be
q\,\xi(x|\chi,M)=\frac{q}{s_\chi}\,m_\chi(x)\le m_\chi(x)\le p_\psi(x),
\ee
where we used $q<s_\chi$ and that $m_\chi(x)$ is a minimum over a set containing $\psi$. Integrating over the probability measure $\nu_\psi$ gives $q\int\xi(x|\chi,M)\,d\nu_\psi\le p_\psi(x)$, so the numerator of Eq.~\eqref{eq:capprivate} is nonnegative. Summing it over $x$ gives $1-q$, so $\xi(\cdot|\psi,M)$ is a probability distribution.

\emph{Born rule.} By Eqs.~\eqref{eq:mucap} and~\eqref{eq:capprivate}, for every pure state $\psi$ and every finite-outcome POVM $M$,
\begin{align}
\int_\La\xi(x|\lambda,M)\,d\mu_\psi&=q\int_\Xi\xi(x|\chi,M)\,d\nu_\psi(\chi)\nonumber\\
&\quad+(1-q)\,\xi(x|\psi,M)=p_\psi(x).
\end{align}
Note that the model is the same for all pairs of states.

\emph{Epistemic overlap.} Let $\psi,\phi$ satisfy $\epsilon:=1-\wq(\psi,\phi)\le\frac1{4\pi d^{3/2}}$. The private ontic states of $\psi$ and $\phi$ are different, so only the centre parts can overlap. By Eq.~\eqref{eq:gpsi}, $\min\{g_\psi(\chi),g_\phi(\chi)\}$ equals $1/V$ if $\chi$ lies in both caps and $0$ otherwise. Hence
\begin{align}
\wc(\psi,\phi)&\ge q\int_\Xi\min\{g_\psi,g_\phi\}\,d\sigma\nonumber\\
&=q\,\frac{\sigma\bigl(B(\psi,s)\cap B(\phi,s)\bigr)}{V}.\label{eq:capint}
\end{align}
Since $\epsilon\le\frac1{4\pi d^{3/2}}<\frac1{4\sqrt d}=s$, the number $r=s-\epsilon$ is positive. If $\chi\in B(\psi,r)$, then $\chi\in B(\psi,s)$, and by Lemma~\ref{lem:triangle}
\begin{align}
1-\wq(\chi,\phi)&\le\bigl[1-\wq(\chi,\psi)\bigr]+\bigl[1-\wq(\psi,\phi)\bigr]\nonumber\\
&\le r+\epsilon=s,
\end{align}
so also $\chi\in B(\phi,s)$. Hence $B(\psi,r)\subseteq B(\psi,s)\cap B(\phi,s)$, and Eq.~\eqref{eq:capint} together with Lemma~\ref{lem:capvolume} gives
\be\label{eq:ratio}
\wc(\psi,\phi)\ge q\,\frac{r^{2(d-1)}}{s^{2(d-1)}}=q\,(1-y)^{2(d-1)},\qquad y:=\frac{\epsilon}{s}.
\ee
Since $s=1/(4\sqrt d)$ and $\epsilon\le1/(4\pi d^{3/2})$,
\be
y=4\sqrt d\,\epsilon\le\frac{4\sqrt d}{4\pi d^{3/2}}=\frac{1}{\pi d}\le1.
\ee
We now use Bernoulli's inequality: $(1-y)^N\ge1-Ny$ for $0\le y\le1$ and every integer $N\ge1$. (It holds for $N=1$, and if it holds for $N$, then $(1-y)^{N+1}\ge(1-Ny)(1-y)=1-(N+1)y+Ny^2\ge1-(N+1)y$, using $1-y\ge0$.) With $N=2(d-1)$,
\be
(1-y)^{2(d-1)}\ge1-\frac{2(d-1)}{\pi d}=1-\frac2\pi\,\frac{d-1}d>1-\frac2\pi .
\ee
Inserting this into Eq.~\eqref{eq:ratio} gives $\wc(\psi,\phi)>\frac7{16}\bigl(1-\frac2\pi\bigr)$.
\end{proof}


\subsection*{Low-dimensional constructions}\label{app:low-dim}

The construction of Theorem~\ref{thm:construction} uses $n$ states in
dimension $d=n+1$, so that letting the quantum overlap tend to unity
requires the dimension to grow linearly with the number of states. We now
show that the same separation can be achieved with far fewer dimensions,
namely with $n\gg d$ states. To this end, first we replace the orthonormal vectors
$\ket i$ in Eq.~\eqref{eq:states} by low-overlap spherical codes, also known
as Grassmannian line packings~\cite{LHS,Renes,RoySuda,Heredia}.

\begin{theorem}\label{thm:packing}
Let $k\ge3$ and let $\varphi_1,\dots,\varphi_n\in\mathbb C^m$ be unit vectors
with overlap
$\varepsilon=\max_{i\ne j}|\braket{\varphi_i}{\varphi_j}|\le\frac1{2(k-1)}$.
Let $a=\frac{k-2}k$ and
$\ket{\psi_i}=\sqrt a\,\ket0+\sqrt{1-a}\,\ket{\varphi_i}\in\mathbb C^{m+1}$.
Then (i) every $(k+1)$-subset is antidistinguishable; (ii) every pair
satisfies $|\braket{\psi_i}{\psi_j}|\ge s_k\equiv1-\frac{2k-1}{k(k-1)}$, so
that $\wq\ge1-\sqrt{1-s_k^2}\ge1-2/\sqrt{k-1}$; and (iii) every ontological
model satisfies $\mwc\le\frac{k-1}{n-1}$.
\end{theorem}
\begin{proof}
(i) Fix a $(k+1)$-subset $S$, let $\Phi_S$ be the Gram matrix of
$\{\varphi_i\}_{i\in S}$, and let $x=\frac{k-1}k$. Then
\be
  G_S=aJ+(1-a)\Phi_S=\frac ax\bigl[(1-x)\id+xJ\bigr]+B,
\ee
with $B=(1-\frac ax)\id+(1-a)(\Phi_S-\id)$. By Example~3.3 of
Ref.~\cite{JRS}, $(1-x)\id+xJ$ on $k+1$ indices is $k$-incoherent. The
matrix $B$ is Hermitian with diagonal entries $1-\frac ax=\frac1{k-1}$, and
each row has $k$ off-diagonal entries of modulus at most
$(1-a)\varepsilon=\frac{2\varepsilon}k$, so its off-diagonal row sums are at
most $2\varepsilon\le\frac1{k-1}$. A diagonally dominant Hermitian matrix is a
sum of a nonnegative diagonal matrix and positive semidefinite blocks
$\bigl(\begin{smallmatrix}|b_{ij}|&b_{ij}\\ \bar b_{ij}&|b_{ij}|
\end{smallmatrix}\bigr)$ supported on pairs of indices; hence $B$ is
$2$-incoherent and in particular $k$-incoherent. Sums of $k$-incoherent
matrices are $k$-incoherent, so by Theorem~3.2 of Ref.~\cite{JRS} the
set $S$ is antidistinguishable.
(ii) follows from $|\braket{\psi_i}{\psi_j}|\ge a-(1-a)\varepsilon\ge s_k$ and
$1-s_k^2\le2(1-s_k)\le\frac4{k-1}$.
(iii) follows from Corollary~\ref{cor:perstate}.
\end{proof}


\textit{Polynomial-phase codes.---}
Explicit low-overlap codes can be obtained from
polynomial phase vectors over a finite field. Let $p$ be a prime and let
$\mathbb F_p=\{0,1,\dots,p-1\}$ denote the field of integers modulo $p$, and let $\mathbb F_p[x]$ denote the set of polynomials in a variable $x$
with coefficients in $\mathbb F_p$, evaluated modulo $p$. We label an orthonormal basis of $\mathbb C^p$ by the field elements, $\{\ket x\}_{x\in\mathbb F_p}$. For $2\le t<p$ and every polynomial $f\in\mathbb F_p[x]$ with $f(0)=0$ and $\deg f\le t$, we define
\be\label{eq:weilcode}
  \ket{\varphi_f}=\frac1{\sqrt p}\sum_{x\in\mathbb{F}_p}
  e^{2\pi\im f(x)/p}\ket x\;\in\;\mathbb C^p ,
\ee
where $f(x)\in\mathbb F_p$ is read as an integer in $\{0,\dots,p-1\}$.
There are $p^t$ such polynomials, since each of the $t$ coefficients of $x,x^2,\dots,x^t$ can be chosen freely, and they yield $p^t$ distinct states. For two different polynomials, $f\ne g$, the difference
$h=g-f$ satisfies $h(0)=0$ and $1\le\deg h\le t$, and the Weil bound for
additive character sums~\cite{Weil,LN} gives
\be\label{eq:weilbound}
  |\braket{\varphi_f}{\varphi_g}|
  =\frac1p\Bigl|\sum_{x\in\mathbb{F}_p}e^{2\pi\im h(x)/p}\Bigr|
  \le\frac{t-1}{\sqrt p}.
\ee
Hence the vectors~\eqref{eq:weilcode} form a code of $n=p^t$ unit vectors
in $\mathbb C^p$ with overlap $\varepsilon\le(t-1)/\sqrt p$, and
Theorem~\ref{thm:packing} applies in dimension $d=p+1$ whenever
\be\label{eq:weilcond}
  \sqrt p\ge2(k-1)(t-1).
\ee
This condition expresses the basic trade-off of the construction:
increasing $t$ enlarges the code exponentially in $t$, but increases its
overlap linearly in $t$. Increasing $k$, and hence $\wq$, requires a
proportionally smaller overlap.

\textit{MUB codes.---}We first fix the degree
$t=2$, so that $n=p^2$. In this case the overlap is known exactly: for an odd prime $p$, the vectors~\eqref{eq:weilcode} with $f(x)=ax^2+bx$ form $p$ orthonormal bases, labeled by $a$, which together with the computational basis constitute a complete set of $p+1$ mutually unbiased bases~\cite{Ivanovic,WoottersFields}. Vectors with the same $a$ are orthogonal, and vectors with different $a$ have overlap exactly $1/\sqrt p$, since quadratic Gauss sums have modulus $\sqrt p$. Hence $\varepsilon=1/\sqrt p$, and choose the
largest $k$ allowed by Eq.~\eqref{eq:weilcond}, namely
$k=1+\lfloor\sqrt p/2\rfloor$. Theorem~\ref{thm:packing}-(iii) then gives
\be\label{eq:famA}
  \mwc\le\frac{k-1}{n-1}=\frac{\lfloor\sqrt p/2\rfloor}{p^2-1}
  =O\bigl(p^{-3/2}\bigr)=O\bigl(d^{-3/2}\bigr),
\ee
since the numerator grows only as $\sqrt p$ while the number of states
grows as $p^2$. At the same time, Theorem~\ref{thm:packing}-(ii) gives
$1-\wq\le\sqrt{1-s_k^2}\le2/\sqrt{k-1}$, which follows from
$1-s_k\le2/(k-1)$ and $1-s_k^2\le2(1-s_k)$. With
$k-1=\lfloor\sqrt p/2\rfloor$, i.e., $k=\Theta(\sqrt p)$, this yields
\be\label{eq:famAwq}
  \wq\ge1-\frac2{\sqrt{\lfloor\sqrt p/2\rfloor}}
  =1-O\bigl(p^{-1/4}\bigr)=1-O\bigl(d^{-1/4}\bigr).
\ee
Representative values are listed in
Table~\ref{tab:A}. For general $t$, fixing $k\ge3$, and hence a dimension-independent lower bound on $\wq$, and choosing the largest degree $t=1+\lfloor\sqrt p/(2(k-1))\rfloor$ allowed by Eq.~\eqref{eq:weilcond} gives $n=p^t$ states and $\mwc\le2(k-1)\exp[-\sqrt p\ln p/(2(k-1))]$, a decay faster than any power of the dimension.

\begin{table}[t]
\begin{ruledtabular}
\begin{tabular}{rrrcc}
$d$ & $k$ & $n$ & $\wq\ge$ & $\mwc\le$\\
\hline
102 & 6 & $1.0\times10^4$ & 0.23 & $4.9\times10^{-4}$\\
1010 & 16 & $1.0\times10^6$ & 0.51 & $1.5\times10^{-5}$\\
10008 & 51 & $1.0\times10^8$ & 0.72 & $5.0\times10^{-7}$\\
100004 & 159 & $1.0\times10^{10}$ & 0.84 & $1.6\times10^{-8}$\\
\end{tabular}
\end{ruledtabular}
\caption{MUB codes ($t=2$, $k=1+\lfloor\sqrt p/2\rfloor$, $n=p^2$,
$d=p+1$), with $\wq\ge1-\sqrt{1-s_k^2}$ and $\mwc\le\frac{k-1}{n-1}$.}
\label{tab:A}
\end{table}

\textit{Greedy codes.---} Random constructions yield considerably larger codes. By the greedy (Gilbert--Varshamov) argument~\cite{Gilbert,ConwaySloane}, using that a spherical cap $\{y:|\braket xy|>\varepsilon\}$ in $\mathbb C^m$ has normalized measure $(1-\varepsilon^2)^{m-1}$, there exist
\be\label{eq:greedy}
  n\ge(1-\varepsilon^2)^{-(m-1)}\ge\exp\bigl[\varepsilon^2(m-1)\bigr]
\ee
unit vectors in $\mathbb C^m$ with overlap at most $\varepsilon$, where we used $-\ln(1-x)\ge x$. Inserting the largest overlap allowed by Theorem~\ref{thm:packing},
$\varepsilon=\frac1{2(k-1)}$, with $m=d-1$, we obtain
$n\ge\exp[(d-2)/(4(k-1)^2)]$ states in $\mathbb C^d$ satisfying the conditions of Theorem~\ref{thm:packing}. Since $n\ge2$, its part (iii) gives
\be\label{eq:greedymean}
  \mwc\le\frac{k-1}{n-1}\le\frac{2(k-1)}n
  \le2(k-1)\exp\Bigl[-\frac{d-2}{4(k-1)^2}\Bigr].
\ee
For fixed $k$, i.e., at a fixed lower bound on $\wq$, the mean epistemic overlap thus decays exponentially with the dimension.

Letting $k$ grow with the dimension
makes the quantum overlap tend to unity while the epistemic overlap still
vanishes. Let $k$ be the integer nearest to $d^{1/3}$, with $d\ge27$, so
that $k\ge3$. Then $(k-1)^2\le d^{2/3}$, and since $d-2\ge d/2$, the exponent
in Eq.~\eqref{eq:greedymean} satisfies
$(d-2)/[4(k-1)^2]\ge d^{1/3}/8$. Together with $k-1\le d^{1/3}$ this gives
\be\label{eq:joint1}
  \mwc\le2\,d^{1/3}\,e^{-d^{1/3}/8}
  =\exp\bigl[-\Omega(d^{1/3})\bigr].
\ee
At the same time, Theorem~\ref{thm:packing}-(ii) gives
$\wq\ge1-2/\sqrt{k-1}$, and $k-1\ge d^{1/3}-\frac32\ge\frac12d^{1/3}$ for
$d\ge27$, so that
\be\label{eq:joint2}
  \wq\ge1-2\sqrt2\,d^{-1/6}=1-O\bigl(d^{-1/6}\bigr).
\ee
Hence $\mwc\to0$ faster than any power of $d$ while $\wq\to1$;
representative values are listed in Table~\ref{tab:joint}.

\begin{table}[t]
\begin{ruledtabular}
\begin{tabular}{rrcc}
$d$ & $k$ & $\wq\ge$ & $\mwc\le$\\
\hline
$10^4$ & 22 & 0.58 & $10^{-1.1}$\\
$10^5$ & 46 & 0.71 & $10^{-3.7}$\\
$10^6$ & 100 & 0.80 & $10^{-9.1}$\\
\end{tabular}
\end{ruledtabular}
\caption{Greedy codes with $k$ the integer nearest to $d^{1/3}$: both $\wq\to1$ and
$\mwc\to0$.}
\label{tab:joint}
\end{table}

\textit{Random frames.---}
The diagonal-dominance argument in Theorem~\ref{thm:packing} controls every
entry of the Gram matrix $\Phi_S$ separately and therefore requires an overlap
$\varepsilon\lesssim1/k$, which by the Welch bound forces $d\gtrsim k^2$.
Antidistinguishability, however, depends only on the spectrum of the Gram
matrices of $(k+1)$-subsets, and this can be controlled much more efficiently.
A \emph{frame} in $\mathbb C^m$ is a collection of $n$ unit vectors
$\{\varphi_j\}_{j=1}^n$ that may be highly overcomplete, $n\gg m$. In a
\emph{random frame}, the vectors are drawn independently at random; a standard
choice is to take the columns of an $m\times n$ matrix with independent complex
Gaussian entries and normalize them. Such a frame cannot be orthonormal, but,
with high probability, every small subset of its vectors is nearly orthonormal.
This is quantified by the restricted isometry property (RIP), introduced in
compressed sensing~\cite{CandesTao,Baraniuk}: the frame satisfies the RIP of
order $r$ with constant $\delta\in(0,1)$ if the Gram matrix $H_S$ of every subset
$\{\varphi_j\}_{j\in S}$ with $|S|=r$ has all eigenvalues in
$[1-\delta,1+\delta]$, i.e., if every $r$ of the vectors span an
$r$-dimensional subspace and are close to an orthonormal basis of it. The RIP is
a weaker requirement than a small overlap. By Gershgorin's theorem, a code with
overlap $\varepsilon$ satisfies the RIP of order $r$ with $\delta=(r-1)\varepsilon$, so
the RIP generalizes the overlap condition of Theorem~\ref{thm:packing}. The
converse fails: for random vectors in $\mathbb C^m$, each off-diagonal entry of
$H_S$ is typically of order $1/\sqrt m$, so the entrywise bound on the deviation
$\|H_S-\id\|$ is of order $r/\sqrt m$, whereas the actual deviation is only of
order $\sqrt{r/m}$, owing to cancellations among the random entries. As a result,
random frames satisfy the RIP of order $k+1$ already in dimension
$m=O(k\ln(n/k))$, instead of the $m=O(k^2\ln n)$ required by the overlap
condition.

\begin{theorem}\label{thm:rip}
Let $k\ge7$, let $\varphi_1,\dots,\varphi_n\in\mathbb C^m$ satisfy the RIP of order $k+1$ with constant $\delta=\frac12$, and let
$\ket{\psi_i}=\sqrt a\,\ket0+\sqrt{1-a}\,\ket{\varphi_i}\in\mathbb C^{m+1}$ with $a=\frac{k-1}{k+1}$. Then (i) every $(k+1)$-subset is antidistinguishable; (ii) every pair satisfies $|\braket{\psi_i}{\psi_j}|\ge\frac{k-2}{k+1}$, so that $\wq\ge1-\sqrt{6/(k+1)}$; and (iii) every ontological model satisfies $\mwc\le\frac{k-1}{n-1}$.
\end{theorem}
\begin{proof}
(i) Fix a $(k+1)$-subset $S$ and let $x=\frac{k-1}k$. As in the proof of Theorem~\ref{thm:packing},
\be
  G_S=aJ+(1-a)H_S=\frac ax\bigl[(1-x)\id+xJ\bigr]+B,
\ee
now with $B=c\,\id+(1-a)(H_S-\id)$ and $c=1-\frac ax=\frac1{k+1}$. The first term is $k$-incoherent~\cite{JRS}. Since the eigenvalues of $H_S$ lie in $[\frac12,\frac32]$ and $(1-a)\delta=\frac1{k+1}=c$, the eigenvalues of $B$ lie in $[0,\frac2{k+1}]$. Hence $B\succeq0$, $\Tr B=1$, and $\|B\|_F^2\le\frac4{k+1}\le\frac12(\Tr B)^2$ for $k\ge7$. Every positive semidefinite $(k+1)\times(k+1)$ matrix $M$ with $\|M\|_F^2\le\frac12(\Tr M)^2$ is $k$-incoherent; this follows from the proof of Theorem~2 of Ref.~\cite{JLRS}, which depends only on the spectrum of $M$. Thus $G_S$ is $k$-incoherent, and $S$ is antidistinguishable~\cite{JRS}.
(ii) By Cauchy interlacing, every $2\times2$ principal submatrix of $H_S$ has eigenvalues $1\pm|\braket{\varphi_i}{\varphi_j}|\in[\frac12,\frac32]$, so $|\braket{\varphi_i}{\varphi_j}|\le\frac12$ and $|\braket{\psi_i}{\psi_j}|\ge a-\frac{1-a}2=\frac{k-2}{k+1}$. With $s=\frac{k-2}{k+1}$, $1-s^2\le2(1-s)=\frac6{k+1}$.
(iii) follows from Corollary~\ref{cor:perstate}.
\end{proof}

For $3\le k\le6$, the same argument applies with a smaller $\delta$ or a slightly smaller $a$. Frames with the RIP of order $k+1$ and $\delta=\frac12$ exist whenever $m\ge C(k+1)\ln\frac{en}{k+1}$ for a universal constant $C$, e.g., random Gaussian frames~\cite{CandesTao,Baraniuk}. With $m=d-1$, Theorem~\ref{thm:rip} thus applies to
\be\label{eq:ripn}
  n=\frac{k+1}{e}\exp\Bigl[\frac{d-1}{C(k+1)}\Bigr]
\ee
states in $\mathbb C^d$, and part (iii) gives
\be\label{eq:ripmean}
  \mwc\le\frac{2(k-1)}{n}\le2e\exp\Bigl[-\frac{d-1}{C(k+1)}\Bigr].
\ee
For fixed $k$, the mean epistemic overlap therefore decays exponentially with the dimension, and the required dimension grows only logarithmically with the number of states. Letting $k$ grow as $k\approx\sqrt d$ yields simultaneously
\be\label{eq:ripjoint}
  \wq\ge1-O\bigl(d^{-1/4}\bigr),\qquad \mwc\le\exp\bigl[-\Omega(\sqrt d)\bigr],
\ee
while choosing $n=k^2$, which requires only $d=O(k\ln k)$, yields $\wq\ge1-O(\sqrt{\ln d/d})$ and $\mwc=O(\ln d/d)$. Table~\ref{tab:compare} in the main text summarizes the scaling of all constructions.

\end{document}